%% file: reach_backend.tex
\documentclass{ws-jai}

\usepackage[flushleft]{threeparttable}
\usepackage{graphicx}
\usepackage{tabularx}
\usepackage{xcolor}
\usepackage{amsmath}
\usepackage[normalem]{ulem}   
\usepackage{siunitx}
\usepackage{tikz}
\usepackage{array}
\usepackage{soul}
\usepackage[colorlinks=true,linkcolor=blue,citecolor=blue,urlcolor=blue]{hyperref}
\usepackage{comment}
\usepackage[version=4]{mhchem}

\DeclareSIUnit{\sample}{S}
\usetikzlibrary{arrows.meta, calc, fit}

\begin{document}

\markboth{A. Magro et al.}{The REACH backend}

%
\catchline{}{}{}{}{}
%

\title{The REACH backend: control, monitoring and verification of remote multi-receiver 21-cm radiometers}

\author{{
A.~Magro$^{1,\dag}$,
R.~S.~Patel$^{2,3}$,
S.~Pegwal$^{4}$,
G.~Allen$^{5}$,
D.~Anstey$^{2,3}$,
K.~Artuc$^{2,3}$,
G.~Bernardi$^{6}$,
H.~T.~J.~Bevins$^{7,8}$,
M.~Bucher$^{5,9}$,
S.~Carey$^{2}$,
J.~Cavillot$^{10}$,
A.~S.~Chu$^{2,3}$,
W.~Croukamp$^{5}$,
J.~Cumner$^{2,3}$,
S.~Dasgupta$^{3,11}$,
A.~K.~Dash$^{2,3}$,
E.~de~Lera~Acedo$^{2,3}$,
D.~I.~L.~de~Villiers$^{5}$,
J.~Dhandha$^{3,11}$,
A.~Dragovic$^{2,3}$,
J.~A.~Ely$^{2}$,
A.~Fialkov$^{3,11}$,
T.~Gessey-Jones$^{2,3}$,
W.~J.~Handley$^{3,11}$,
C.~Kirkham$^{2,3}$,
G.~Kulkarni$^{12}$,
S.~A.~K.~Leeney$^{2,3}$,
P.~D.~Meerburg$^{13}$,
S.~Mittal$^{14}$,
D.~Molnar$^{2,3}$,
J.~H.~N.~Pattison$^{2,3}$,
C.~M.~Pieterse$^{5}$,
J.~R.~Pritchard$^{15}$,
G.~M.~Z.~Rajpoot$^{2,3}$,
N.~Razavi-Ghods$^{2}$,
D.~Robins$^{2,3}$,
I.~L.~V.~Roque$^{2}$,
A.~Saxena$^{2,3}$,
K.~H.~Scheutwinkel$^{2,3}$,
E.~Shen$^{2,3}$,
P.~H.~Sims$^{2,3}$,
M.~Spinelli$^{16,17}$
and J.~Zhu$^{2,18}$}}

\address{{
$^{1}$Institute of Space Sciences and Astronomy, University of Malta, Msida, MSD 2080, Malta\\
$^{2}$Astrophysics Group, Cavendish Laboratory, University of Cambridge, J.~J. Thomson Avenue, Cambridge, CB3 0US, UK\\
$^{3}$Kavli Institute for Cosmology in Cambridge, University of Cambridge, Madingley Road, Cambridge, CB3 0HA, UK\\
$^{4}$Department of Electrical Engineering, University of Cape Town, Cape Town, 7701, South Africa\\
$^{5}$Department of Electrical and Electronic Engineering, Stellenbosch University, Stellenbosch, 7602, South Africa\\
$^{6}$INAF-Istituto di Radio Astronomia, Via Gobetti 101, Bologna, 40129, Italy\\
$^{7}$Department of Physics, Imperial College London, Blackett Laboratory, Prince Consort Road, London SW7 2AZ, UK\\
$^{8}$I-X Centre for AI in Science, Translation and Innovation Hub (I-HUB), Imperial College London, White City Campus, 84 Wood Lane, London W12 0BZ, UK\\
$^{9}$Laboratoire AstroParticule et Cosmologie, Universit\'e Paris-Cit\'e, 10 Rue Alice Domon et L\'eonie Duquet, Paris, 75013, France\\
$^{10}$Antenna Group, Universit\'e catholique de Louvain, Louvain-la-Neuve, 1348, Belgium\\
$^{11}$Institute of Astronomy, University of Cambridge, Madingley Road, Cambridge, CB3 0HA, UK\\
$^{12}$Department of Theoretical Physics, Tata Institute of Fundamental Research, Homi Bhabha Road, Mumbai, 400005, India\\
$^{13}$Faculty of Science and Engineering, University of Groningen, Nijenborgh 4, Groningen, 9747 AG, Netherlands\\
$^{14}$Manipal Institute of Technology, Bengaluru, Manipal Academy of Higher Education, Manipal, India\\
$^{15}$Max Planck Institute for Radio Astronomy, Auf dem H\"ugel 69, 53121 Bonn, Germany\\
$^{16}$Observatoire de la C\^ote d'Azur, Nice, France\\
$^{17}$Department of Physics and Astronomy, University of the Western Cape, Robert Sobukhwe Road, Bellville, 7535, South Africa\\
$^{18}$National Astronomical Observatory, Chinese Academy of Sciences, Beijing, 100101, China}}

\maketitle

\corres{$^{\dag}$A. Magro, alessio.magro@um.edu.mt}

\begin{history}
\received{(Day Month Year)};
\accepted{(Day Month Year)};
\published{(Day Month Year)}
\end{history}

\begin{abstract}
The Radio Experiment for the Analysis of Cosmic Hydrogen (REACH) aims to detect the sky-averaged \SI{21}{\centi\meter} signal from the Cosmic Dawn and the Epoch of Reionisation using radiometers that are calibrated in the field. The instrument is deployed in the radio-quiet zone near the SKA core in the Karoo, South Africa, and is controlled remotely via a satellite link. We describe the REACH backend, which comprises the digital spectrometer, power distribution, site server, and network between the receivers and the site's router, together with the software that operates them. Multiple receivers at a site share a single digital spectrometer, and multiple sites are operated from a central hub. Observations are defined as sequences of operations, validated before execution and scheduled remotely, and a failure confined to one receiver does not interrupt observations on the others. Devices are powered only while in use, and monitoring data remain on site until queried, keeping monitoring traffic over the satellite link low. Hardware faults are investigated using a laboratory setup with the receiver and processing hardware of a deployed site, while the software is verified against a digital twin that emulates a complete multi-receiver site at the device protocol level. Faults can be injected into the twin to reproduce and investigate failure scenarios, and several failures observed on the deployed single-receiver instrument have been reproduced.  The resulting backend architecture supports the operation of multiple receivers, with two receivers observing simultaneously since October 2026 at the Karoo site.
\end{abstract}


\section{Introduction}
\label{sec:intro}

The sky-averaged (global) \SI{21}{\centi\meter} signal of neutral hydrogen traces the thermal history of the intergalactic medium from the Dark Ages through Cosmic Dawn to the Epoch of Reionisation. It is four to five orders of magnitude weaker than the Galactic and extragalactic foregrounds, and frequency-dependent systematics introduced by the instrument can mimic or obscure it. Several experiments are attempting the measurement with single-antenna radiometers, among them EDGES \citep{bowman2018, cappallo2025}, SARAS~3 \citep{singh2022}, EIGSEP \citep{bye2026}, PRI\textsuperscript{Z}M \citep{philip2019} and MIST \citep{monsalve2024}.

The Radio~Experiment~for~the~Analysis~of~Cosmic~Hydrogen (REACH) \citep{delera2022} addresses instrumental systematics by calibrating the receiver in the field. A switched set of calibration sources is observed alongside the sky, and the reflection coefficients of the sources, the low-noise amplifier (LNA) and the antenna are measured with a vector network analyser (VNA). The signal, the foregrounds and the instrument are then modelled jointly in a Bayesian analysis framework. The receiver and its calibration are described by \citet{roque2025} and the antenna design by \citet{cumner2022}. An initial description of the digital backend and management software was given by \citet{magro2023} before the instrument was shipped to South Africa. 

Global \SI{21}{\centi\meter} experiments are deployed at remote, radio-quiet sites where power, communications, and access are limited, and these constraints shape their design. The SARAS~3 receiver and spectrometer are compact and battery-powered \citep{girish2020, nambissan2021} for deployment at isolated sites, including on lakes \citep{singh2022}. PRI\textsuperscript{Z}M observes from Marion Island in the sub-Antarctic \citep{philip2019}, where the ALBATROS stations operate unattended on solar power and their data are recovered on disk during the annual relief voyage \citep{chiang2020}. MIST runs on batteries and has observed from sites in California, Nevada, and the Canadian High Arctic \citep{monsalve2024}. EDGES-3 houses its electronics inside the antenna, performs its calibration measurements autonomously, and has been deployed at three remote sites \citep{cappallo2025}. A system designed for long-term autonomous operation on the Antarctic ice sheet has also been demonstrated \citep{sun2025}. EIGSEP suspends its antenna platform above a canyon floor, with all links to the ground over optical fibre \citep{bye2026}. The instrument papers for these experiments describe the radio-frequency (RF) electronics, calibration, and site infrastructure in detail, whereas the software that schedules, controls, and monitors the instruments has received comparatively little attention.

Monitor and control systems are documented in more detail for larger facilities. The monitor and control system of HERA \citep{deboer2017} records the configuration and telemetry of the array in a central database so that the historical state of the instrument can be reconstructed when tracing failures and systematics \citep{berkhout2024}. The Simons Observatory uses a distributed control system of networked agents, with Grafana dashboards for remote monitoring \citep{koopman2020, koopman2024}, and LOFAR~2.0 stations export metrics and logs to Prometheus, Loki and Grafana \citep{wang2025}. REACH uses a similar open-source monitoring stack, but its sites are connected through satellite links, which favours keeping monitoring data on site and querying them on demand.

Developing control software against simulated hardware is established practice at larger observatories. The control and monitoring software of MeerKAT \citep{jonas2016} is tested in a fully simulated system in which every controlled device is replaced by a simulator, and the simulators can be instructed to produce error conditions during automated regression tests \citep{xaia2017}. The Astra robotic observatory software is tested in the same way against a simulated observatory \citep{pedersen2026}. A digital twin goes further by maintaining a virtual counterpart of the physical system and its state \citep{grieves2017}. In astronomy, the concept has been applied to the structural health of the FAST cable-net \citep{li2020} and to an extended-reality visualisation of ASKAP for monitoring \citep{bednarz2020}. For a calibrated radiometer, the simulated devices must also produce physically consistent data, since the calibration operations only succeed if switch positions, VNA standards, and measured spectra agree.

The first REACH receiver has operated at the Karoo site since November 2023 and had accumulated more than five hundred hours of sky observations before the second receiver was commissioned. A second antenna-receiver system, with a different antenna, has observed alongside it since October 2026, and a laboratory site in Cambridge is used for system characterisation and testing. Each site has its own spectrometer, which may be shared among multiple receivers, so testing software changes on the operational instrument could interrupt or compromise ongoing observations.

The Karoo site is off-grid, powered by solar panels with an inverter and a battery that sustain operation through periods of low or no solar generation. It is connected to the internet through a satellite link with nominal upload and download rates of \SI[per-mode=symbol]{3}{\mega\bit\per\second} and \SI[per-mode=symbol]{10}{\mega\bit\per\second}, subject to weather conditions. Since site visits are costly, the backend must recover from common faults by itself, provide enough diagnostic information for remote troubleshooting, and keep traffic over the link low. Operation of the deployed system has led to substantial changes in the backend since the description of \citet{magro2023}, including the execution of observations on several receivers sharing the spectrometer, the power management of the devices, the central hub with its alerting and remote control, and the digital twin.

This paper describes the design and operation of the REACH backend. Section~\ref{sec:system} gives an overview of a REACH site and its digital backend. Observation control and multi-receiver operation are described in Section~\ref{sec:control}, and monitoring and remote control across sites in Section~\ref{sec:monitoring}. Section~\ref{sec:twin} presents the laboratory replicas and the digital twin, Section~\ref{sec:operations} reports on deployment and operation,  Section~\ref{sec:lessons} discusses the design choices and the lessons learned, and Section~\ref{sec:conclusions} concludes.

\section{System overview}
\label{sec:system}

\begin{figure}[t]
  \centering
  \input{rsp/site.tikz}
  \caption{The REACH instrument layout at the Karoo site with two antennas installed \qty{140}{\meter} apart, at distances of \qty{107}{\meter} and \qty{100}{\meter} from the backend, respectively.  Thick solid lines are used for optical fibres, thin lines for coaxial cable, thick dashed line for thick gauge (\qtyrange[range-phrase=--]{35}{50}{\milli\meter\squared}) DC cables, and thin dashed line for standard \qty{230}{\volt}, \qty{15}{\ampere} AC cable.  Each frontend receiver is powered by \SI{48}{\volt} DC from the service node, the receiver's RF output is fed to the iTPM in the processing node via an optical fibre link for sampling, and a bidirectional fibre link connects the receiver's USB devices to the site server inside the processing node. The PDU and network switch inside the processing node receive power from a \SI{230}{\volt} AC supply and network connectivity via a bidirectional fibre link from the service node, respectively.}
  \label{fig:site}
\end{figure}
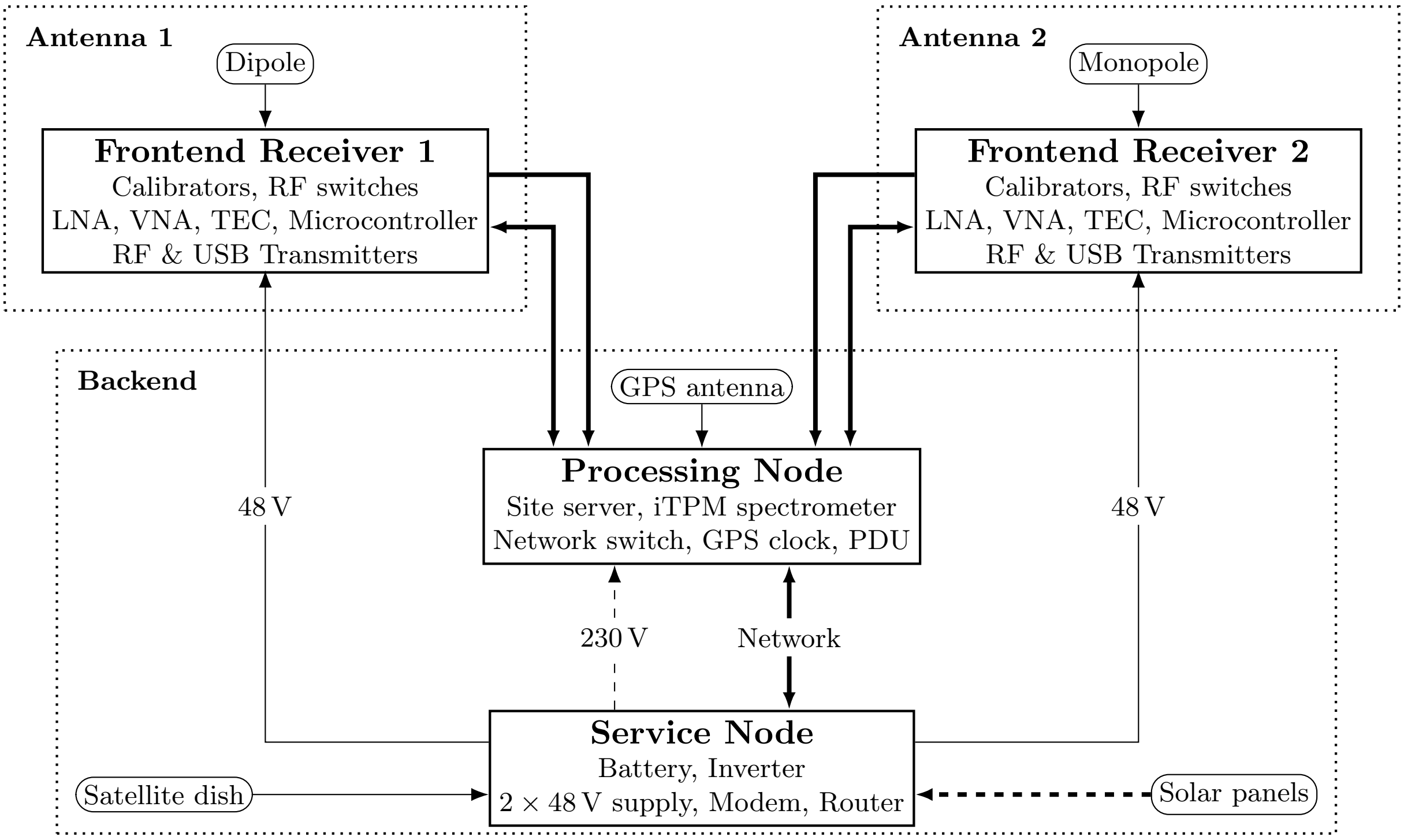

\subsection{Site layout}
\label{sec:site}
The elements of a REACH site and their interconnections are shown in Fig.~\ref{fig:site}. Each antenna on a site is equipped with a dedicated frontend receiver mounted directly beneath it. Every frontend receiver is an RF-shielded and thermally insulated enclosure containing an LNA, calibration sources, mechanical switches, a VNA, a thermoelectric cooler (TEC) for temperature stabilisation, temperature probes, a USB-over-fibre range extender, and a microcontroller board that operates the switches and houses the receiver's DC power supplies \citep{roque2025}. 

Each frontend receiver, on a site, is connected to a common backend via two optical fibres and a coaxial cable. The backend comprises two RF-shielded enclosures, designated as the service node and the processing node. The service node houses the power system and the internet connection of the instrument. The power system consists of two parallel strings of six solar panels at the backend site, with a maximum output of \SI{5.1}{\kilo\watt}, an \SI{8}{\kilo\watt} inverter and a \SI{14.3}{\kilo\watt\hour} lithium iron phosphate (\ce{LiFePO4}) battery. The inverter, the battery and a data logger connected to them are housed in the service node. A dedicated \SI{48}{\volt} DC supply for each frontend receiver, switched remotely through a DC relay, also sits inside the service node and powers the receiver over its coaxial cable. The satellite modem and the router are also in the service node, and the network is extended to the processing node over optical fibre.

The processing node holds a digital spectrometer, a GPS receiver that disciplines the spectrometer’s clock, the site server, a network-controlled power distribution unit (PDU), and a USB-over-fibre range extender for each frontend receiver. Of the two optical fibres from each frontend receiver, one carries the RF signal to the spectrometer and the other connects the receiver's USB devices to the server through its range extender.

Remote site management is facilitated by an additional router housed in the service node and configured for port forwarding. Together with a network-controlled relay in the service node and the PDU in the processing node, this configuration enables remote power cycling of key instrument components, including the frontend receivers, digital spectrometer, and server, in the event of an operational failure. Although the service and processing nodes cannot be independently powered down remotely by design, the entire backend can be power-cycled by remotely switching off the battery backup system, subject to operational constraints.

The Karoo site operates two receivers, with a third antenna and receiver planned for deployment in 2027. The number of receivers at the Cambridge site varies as receivers are assembled, characterised and prepared for deployment. An additional third site, at the Mullard Radio Astronomy Observatory near Cambridge, is planned for antenna testing.

\subsection{Digital backend}
\label{sec:digital}

The REACH spectrometer runs on the Italian Tile Processing Module (iTPM) developed for the SKA Low-Frequency Aperture Array \citep{naldi2017}. Its firmware implements a floating-point polyphase filterbank and power integrator for each of two RF inputs \citep{magro2023}. Each input is sampled at \num{4E8}~samples-per-second with \SI{14}{\bit} resolution and channelised into \num{16384} frequency channels of \SI{12.2}{\kilo\hertz}, and integrated spectra are transmitted to the server using the streaming protocol for exchanging astronomical data (SPEAD packets) \citep{manley2010} over \SI{1}{\giga\bit}~Ethernet. The iTPM integrates spectra over a configurable time, typically \SI{1}{\second}, and longer integrations are formed in software by summing these spectra. The iTPM's sampling clock and time are locked to the GPS receiver, and spectra carry timestamps derived from the GPS and synchronised with the server once per observation.  The server, in turn, synchronises its clock through the network time protocol (NTP), and provides timestamps for the VNA measurements and housekeeping data.

A single iTPM can be shared among two receivers at a site and, in this configuration, it is managed as a shared resource in one of two modes. In direct mode, an observation programs and operates the iTPM itself. In service mode, the spectrometer service manages the iTPM, while observations interact with it through requests to power up the iTPM, configure it, and acquire spectra. The service powers the iTPM through the PDU when the first client connects, and switches it off when the last one disconnects.

\section{Observation control}
\label{sec:control}

All observations at a site are run by software on the site server, which operates the receivers and the shared spectrometer and stores the resulting data on site.

\subsection{Configuration}

The configuration is organised in layers. An instrument layer, common to all sites, contains default settings for each type of device, such as the frequency range and number of points of the VNAs and the iTPM firmware. A site layer overrides all the device settings that differ from their default values while listing the available receivers at a site, the devices assigned to each receiver, the shared iTPM and PDU. The switch configuration, which maps named calibration sources to switch positions, is shared by all receivers, and a site layer can override it for individual sources or as a whole. Therefore, any new site and receiver can be added through configuration alone. A site can also be defined as a variant of another, adding devices or overriding settings of existing ones, which is how test setups that replace part of a site with the digital twin (Section~\ref{sec:twin}) are defined.

\subsection{Observations and scheduling}

An observation is described in a YAML file containing the observation parameters, default timing parameters such as integration times and wait times, and an ordered list of operations. The operations are high-level instrument actions, the main ones listed in Table~\ref{tab:operations}. A block of operations can be repeated at a fixed cadence, which allows a full night of interleaved calibration and sky observations to be described in a single file (Fig.~\ref{fig:obsfile}). Before an observation is scheduled, its operations can be executed in a simulation mode without accessing the hardware. This provides a means of validating the configuration across all the receivers, and reporting potential inconsistencies, such as attempting a VNA measurement before the VNA is powered on, a missing operation parameter or receivers from different sites. The simulation also estimates the duration of an observation, which agrees with the actual execution time to within a few per cent (Section~\ref{sec:operations}).

\begin{wstable}[t]
  \caption{Main observation operations.}
  \begin{tabularx}{\linewidth}{@{}lX@{}}
    \toprule
    Operation & Description \\
    \colrule
    \texttt{power\_on/off\_*} & Switch the receiver's frontend power and connect the microcontroller, VNA or spectrometer \\
    \texttt{enable/disable\_power\_supply} & Switch one of the frontend receiver's power rails \\
    \texttt{switch\_on/off\_mts} & Switch the mechanical transfer switch (MTS) on for VNA measurements, or off for spectrum measurements \\
    \texttt{calibrate\_vna} & Calibrate the VNA with its internal standards and verify the calibration on a test source \\
    \texttt{measure\_s} & Measure the S-parameters of a calibration source, the LNA or the antenna \\
    \texttt{switch\_to\_source} & Select a calibration source or the antenna \\
    \texttt{measure\_spectrum} & Acquire spectra of a source, optionally with three-way switching against an ambient load and a noise source \\
    \texttt{wait\_for\_temperature} & Wait until the receiver reaches a temperature within a tolerance \\
    \texttt{stabilise\_vna\_temperature} & Wait until the VNA temperature is stable \\
    \texttt{observation\_operations} & Repeat a block of operations at a fixed cadence \\
    \texttt{sleep} & Wait for a given time \\
    \botrule
  \end{tabularx}
  \label{tab:operations}
\end{wstable}

\begin{figure}[t]
  \footnotesize
  \begin{minipage}[t]{0.38\linewidth}
\begin{verbatim}
observation:
  name: test_observation
  start_time: now
  store_receiver_temperatures: True
  store_tpm_temperatures: True
  store_bandpass_in_database: True    
  store_s11_in_database: True
  use_spectrometer_service: False

configuration:
  vna_wait_time: 15
  spectrometer_wait_time: 1
  integration_time: 30
  number_of_spectra: 1
  dicke_integration_time: 30
  dicke_number_of_spectra: 1
\end{verbatim}
  \end{minipage}\hfill
  \begin{minipage}[t]{0.6\linewidth}
\begin{verbatim}
operations:
  - power_on_[front_end, spectrometer, ucontroller]
  - power_on_vna
  - calibrate_vna: {power_level: -5, accuracy: 5,
                    max_retries: 3, test_source: vna_test}
  - measure_s: {name: hot, source: thermal_source}
  # ... S11 of the other sources and the LNA
  - measure_spectrum: {name: hot, source: thermal_source}
  # ... spectra of the other sources
  - power_off_vna
  - observation_operations:
      repetitions: 20
      every: 300
      operations:
        - measure_spectrum: {name: obs_ant,
                             source: antenna}
  - power_off_[ucontroller, spectrometer, front_end]
\end{verbatim}
  \end{minipage}
  \caption{An example observation file, shortened. The S-parameters and spectra of the calibration sources are measured once, after a VNA calibration, and the antenna spectra, each with three-way switching against the ambient load and the noise source, are then measured every 5~minutes, 20 times. Parameters not given in an operation are taken from the \texttt{configuration} section. The calibration is verified on a test source whose impedance was measured in the laboratory.}
  \label{fig:obsfile}
\end{figure}

Observations are submitted to a scheduler on the site server, from the command line or remotely through the control interface described in Section~\ref{sec:monitoring}. 
An observation submission specifies the start time, the receivers to be used, and any optional parameter overrides, allowing the same observation file to be reused across different receivers and configurations without explicitly identifying the receivers within the file. Based on the submitted configuration and the estimated observation duration, the scheduler determines when the observation should run and checks for potential scheduling conflicts. Observations with overlapping schedules are permitted, provided that they use different receivers and access the iTPM through the spectrometer service. Once an observation is due, the scheduler launches it in a separate process, allowing multiple observations to run independently. Running observations can be cancelled, in which case the associated receivers are returned to standby. In addition to scheduling individual observations, the scheduler supports planning observations across multiple nights, enabling antenna measurements to be conducted during periods when both the Sun and the Galactic Centre are below the horizon, and no earlier than one hour after sunset, when the receivers have cooled.

\subsection{Multi-receiver execution}

\begin{figure}[t]
  \centering
  \input{rsp/multi_receiver.tikz}
  \caption{A simplified timeline of part of an observation on two receivers sharing an iTPM.  Operations on receiver hardware (VNA measurements, switching between RF paths) are executed upon successful completion of the previous step.  The shared iTPM hardware measures both receivers simultaneously, so must wait for all active receivers to finish their previous measurements at synchronisation points (dotted vertical lines).  When receiver~2 raises an error, it is placed in standby and is no longer considered at synchronisation points, allowing receiver~1's measurements to continue without interruption.}
  \label{fig:multirx}
\end{figure}
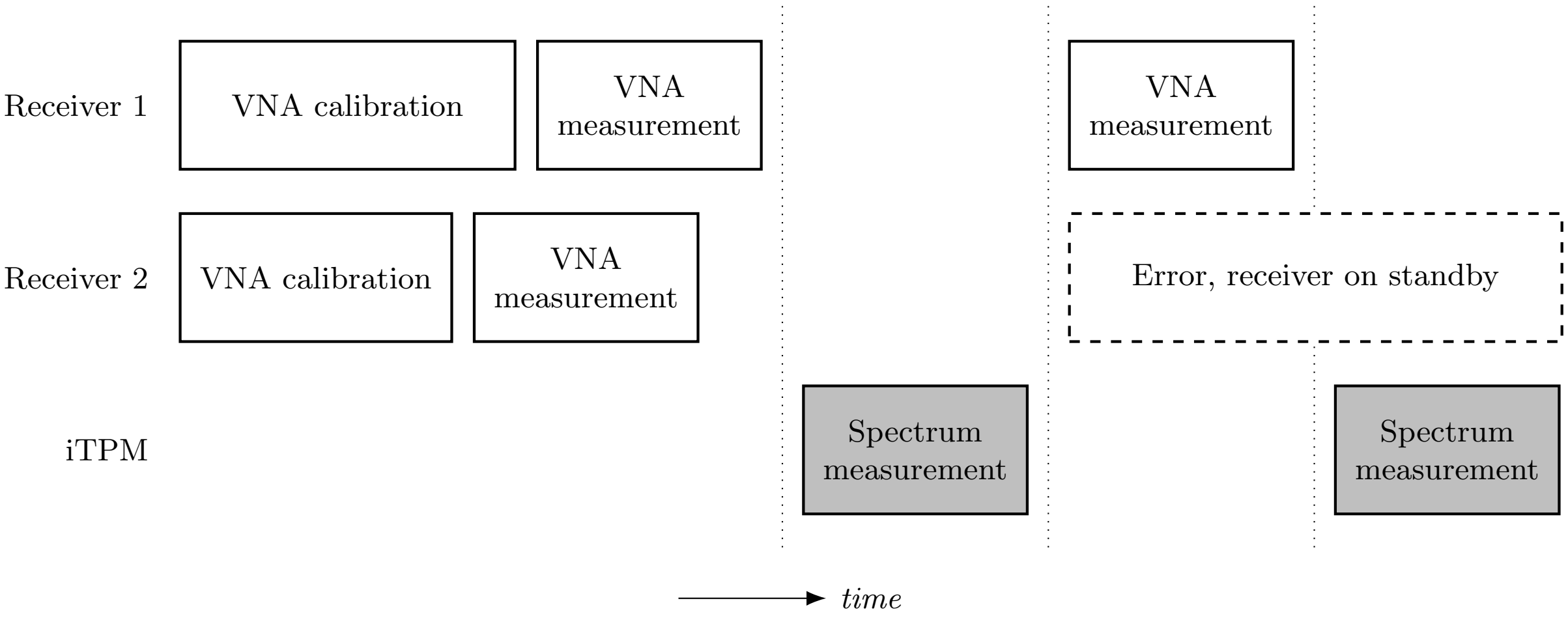

An observation may be run on any or all of a site's receivers.  When the same observation is scheduled for more than one receiver, each operation is performed simultaneously, with each step lasting as long as the slowest receiver.  In this case, the spectrometer will be measuring the same source on each receiver at the same time, with the iTPM powered on, powered off, and programmed at synchronisation points (Fig.~\ref{fig:multirx}).  When an operation fails on one receiver, it is placed on standby, and the failure is reported.  The remaining receiver continues without waiting for it.  When different observations run on different receivers at overlapping times, most operations are performed on each receiver independently.  The shared iTPM is then accessed through the spectrometer service (Section~\ref{sec:digital}).  In this case, the iTPM outputs one spectrum for all channels per second, with each observation's process being responsible for integrating the spectra to the desired duration.

\subsection{Shared devices and power management}

Several processes may need the same device at once: the monitoring service reads the receivers' sensors while observations are running, and remote commands can be sent to devices that an observation is using. Access to the microcontroller and TEC controller, which have a single serial interface each, is serialised between processes with file locks. Observations mark their receivers as in use for their duration, as does the spectrometer service for the iTPM. The monitoring service uses these marks to distinguish a faulty device from one that is switched off, and remote commands that would change a device in use, turn off the iTPM or cancel a running observation are carried out only after the operator confirms them.

Each frontend receiver at the Karoo site is powered from the site's battery system through a DC relay controlled by a digital output from a data logger. The data logger can only be accessed through its vendor's web portal, which does not expose a programmable interface. To enable remote control, a service running on the site server drives the portal with a headless browser, retrieves the data presented on its pages, and maintains a single session for all clients. Observations can consequently switch the frontend receivers on and off themselves. Switch-ons are spaced by \SI{60}{\second}, so that the receivers do not start at the same time and their inrush currents do not combine on the battery system and the DC supplies. After switching a frontend on, the observation waits for its microcontroller and TEC controller to answer. If they do not answer, or stop answering, within \SI{60}{\second}, the frontend is power-cycled up to three times before the receiver is stopped. A frontend switched on by an observation is switched off again when its receiver fails or the observation is stopped. The portal does not always confirm a switch-off, in which case the service repeats it every minute until the relay is off, and the receiver is not failed.

The server, network equipment, and GPS receiver remain powered at all times. When no observation is running, the iTPM is switched off, and the receivers are switched off or placed in standby. Switching off unused devices saves power and extends their life. In standby mode, only the supplies of the USB-over-fibre range extender (\SI{5}{\volt}) and the internal fan (\SI{24}{\volt}) remain enabled. Table~\ref{tab:power} gives the power drawn by the site in each state. During an observation, the required devices are powered through the microcontroller-controlled power supplies and the PDU, and switch off when the observation terminates, either normally or following a failure. 

\begin{wstable}[t]
  \caption{Power drawn by the Karoo site in each state, measured by its battery system in 1-minute samples over six weeks following commissioning (see Section~\ref{sec:site} for the solar, inverter and battery capacity). The range is mainly due to the TECs, which draw up to about 100~W per receiver at their 70\% drive limit, depending on the ambient temperature.}
  \begin{tabular}{@{}lcc@{}}
    \toprule
    State & Median (W) & 10--90\% range (W) \\
    \colrule
    Idle, receivers off & 123 & 108--130 \\
    Idle, one receiver in standby & 136 & 112--381 \\
    Observation, two receivers, iTPM off (VNA measurements) & 354 & 220--486 \\
    Observation, one receiver and the iTPM on, the other off & 340 & 237--476 \\
    Observation, two receivers and the iTPM on & 463 & 315--612 \\
    \botrule
  \end{tabular}
  \label{tab:power}
\end{wstable}

\subsection{Data products}

Each observation produces one HDF5 \citep{hdf5} file per receiver containing the spectra, S-parameters, and receiver and iTPM temperatures with their timestamps. As in \citet{magro2023}, the files are self-describing: they also contain the full configuration of the observation, the configuration of the site, and the version of the software, and can be processed without reference to other records. The file of a receiver stopped during an observation maintains the written data, and each file records how the observation ended for its receiver: completed, failed (with the failed operation and the error) or stopped. If the server is interrupted before an observation ends, for example, by a power failure, the file is marked as still running. The data products of an observation also include the state and configuration of each VNA, and the observation's log files. File sizes depend on the operations and integration times in the observation file, and the nightly Karoo observation produces about \SI{290}{\mega\byte} per receiver. Observation outputs are copied daily to the University of Cambridge Research Data Store over the satellite link, outside the VPN tunnel. Observations do not depend on the link, and data accumulate on the server until they can be transferred.

\section{Monitoring and remote control}
\label{sec:monitoring}

A monitoring service on each site server reads the sensors of the receivers and of the iTPM at a configurable cadence, by default every \SI{30}{\second}. On sites with a battery system, it also records the battery's state of charge, the load, and the photovoltaic power, and whether each frontend receiver is switched on. Devices that have been powered on or off are detected periodically, and each device is monitored independently, so a device that disappears abruptly due to power failure or any other reason does not interrupt the monitoring of the others. Prometheus \citep{prometheus}, running on the site server, collects the readings from the monitoring service and stores them. Observations query it at the end of a run to retrieve the receiver temperatures recorded during the observation. Similarly, each software component writes its logs to the server's operating system journal, from which they can be collected and stored as part of the data products of an observation. Grafana Alloy reads the journal and forwards the logs to Grafana Loki on the site server \citep{grafana}. Monitoring metrics are retained for two years and logs for 90 days.

\begin{figure}[t]
  \centering
  \input{rsp/hub.tikz}
  \caption{The hub facilitates communication between the user endpoints and sites operating REACH receivers.  Each site server opens a WireGuard VPN tunnel to the hub, allowing monitoring data to be queried by Grafana, and remote commands from the site's Slack control channel to be forwarded through the proxy service.  Grafana is used to view observation data in dashboards on a website, and monitors each site's logs so alerts can be sent to the site's Slack notifications channel.}
  \label{fig:hub}
\end{figure}
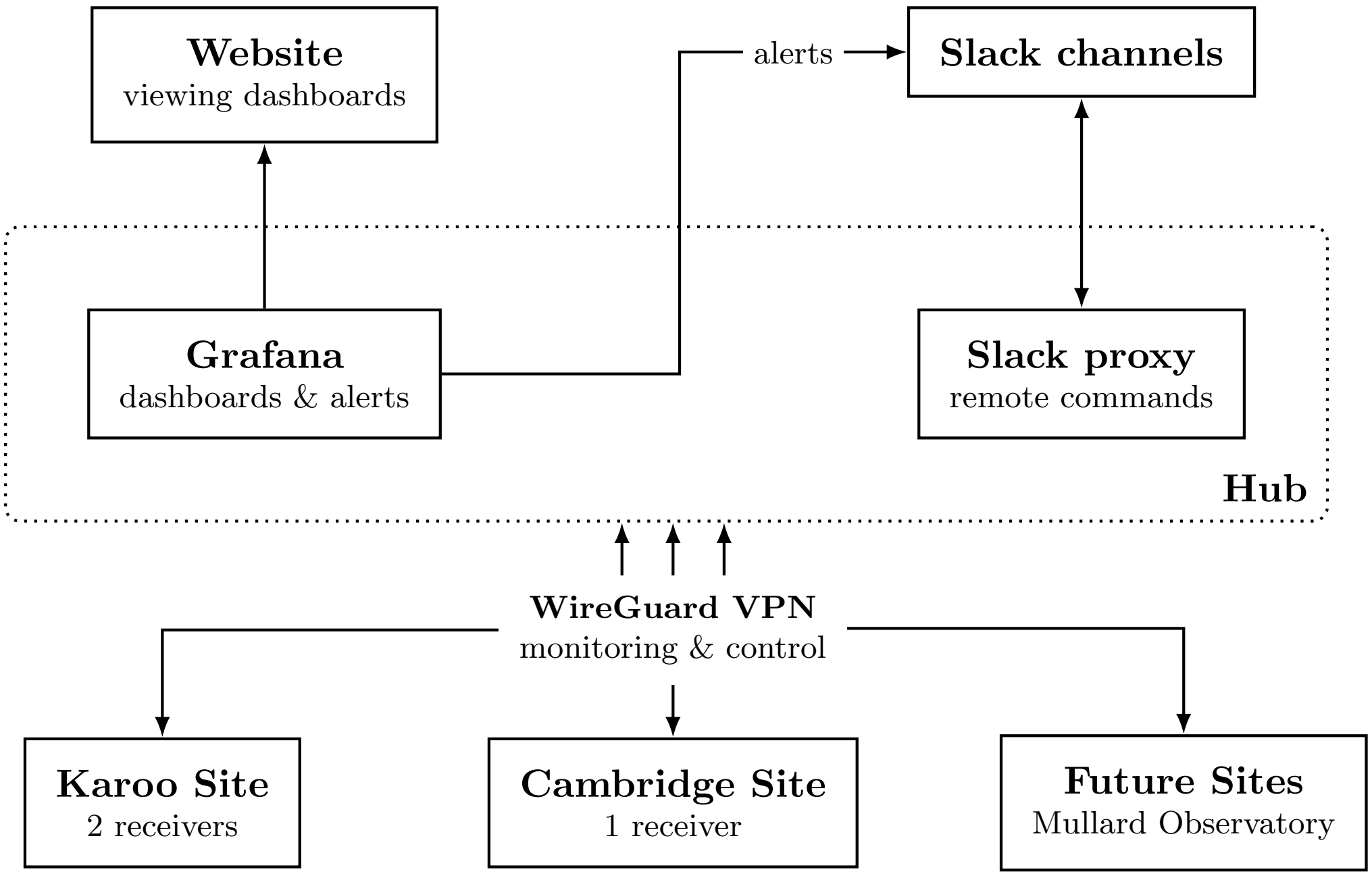

All sites are managed from a central hub, a virtual server that hosts the Grafana dashboards and alerting, and the remote control interface (Fig.~\ref{fig:hub}). It does not route traffic between sites, and monitoring data remain on the site servers. Each site server opens an encrypted WireGuard virtual private network (VPN) tunnel to the hub \citep{donenfeld2017}. Because the connection is initiated by the site, no service on the site server is exposed to the internet. If the site is disconnected from the hub, the tunnel is re-established within about \SI{25}{\second} of the link recovering, the interval of its keepalive packets.

\begin{figure}[t]
  \centering
  \input{rsp/dashboard.tikz}
  \caption{Schematic of the dashboards of the Karoo site. Top: the overview dashboard, with the running and next observations, the last failure, the state of the site and of its battery system, and for each receiver its observation state, frontend, devices and TEC regulation. Bottom: the magnitude of the latest reflection coefficient measurements of four calibration sources on both receivers, so that a change in one receiver stands out.}
  \label{fig:dashboard}
\end{figure}
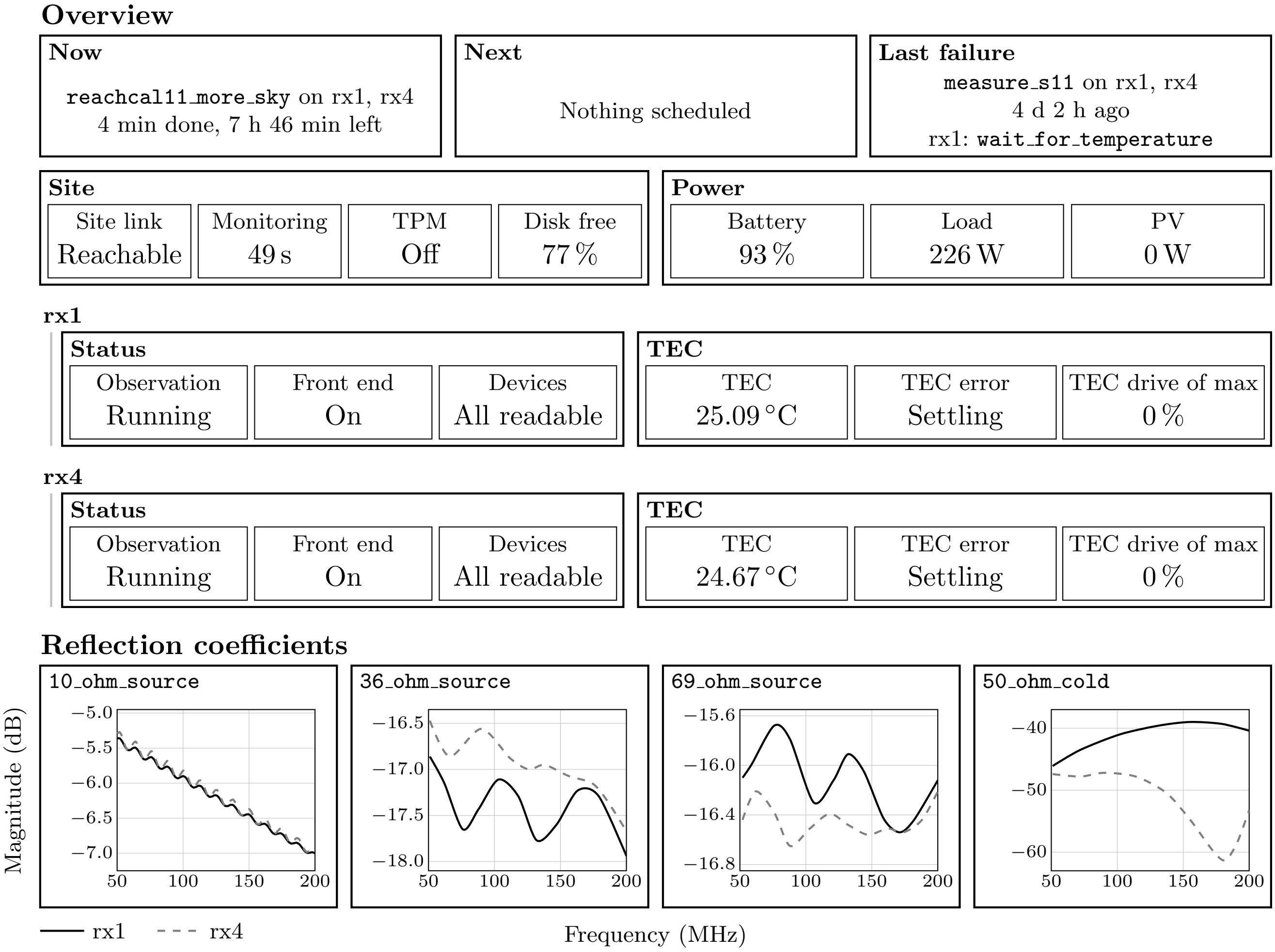

The hub queries a site when a dashboard is viewed, or an alert rule is evaluated, and only the query results are sent to the hub. For each site, the dashboards show the state of the receivers, iTPM, server and battery system, the logs, and the running, scheduled and failed observations. An overview dashboard summarises the state of each site and receiver (Fig.~\ref{fig:dashboard}). 

Observations can also keep the latest spectrum and reflection coefficient of each source and receiver in the site's database, reduced to 512 frequency points, while the full-resolution data remain in the observation files. A dashboard shows each source on all receivers of the site, so that a change in one receiver stands out. Responses that change only when an observation stores a new measurement are cached on the hub, which checks with the site whether they have changed before transferring them again, and the dashboards request only the values they plot. While a site cannot be reached, the last copy of its measurements is still shown, but not of its observations, which would otherwise show an observation as running long after it ended. Together these reduce the data transferred at each refresh of an open instrument status dashboard from about \SI{1.4}{\mega\byte} to \SI{0.2}{\mega\byte}, and to a few kilobytes while the measurements are unchanged. 

The hub evaluates alert rules for each site. Site alerts report an unreachable site, a stopped monitoring service or a full disk, and software alerts report logged errors and failed observations. Device alerts report devices in use that cannot be read and TECs that cannot hold their temperature, and weather alerts report forecasts of strong wind or rain. Alerts that report events, such as logged errors or a failed observation, are notified once, while alerts that report a state, such as an unreachable site, are also notified when they clear. Alerts link to their dashboard panel and can be paused for a site, for instance during a site visit.

Each site has a notification channel and a control channel in the collaboration's Slack workspace. Observations post their progress and errors to the notification channel, where alerts are also routed. Notifications and log entries identify the site and the receiver they refer to. They are sent asynchronously and discarded while the link is down, so observations never wait for the internet. Operators use the control channel to schedule and cancel observations, query the state of the site, power the iTPM and frontends, and send commands to a receiver's microcontroller. Slack requires each command to be acknowledged within three seconds, which cannot be guaranteed over the satellite link. Commands are therefore received and acknowledged by a proxy on the hub, which forwards them to a controller on the site server through the tunnel and answers when the site replies. The proxy connects to Slack itself, so the hub exposes no endpoint for Slack's events. Commands are accepted only in the site's control channel, and the controller accepts them only from the hub, through the tunnel. If Slack is unavailable, operators can log in to the site server with SSH through the hub and the tunnel.

\section{Verification without the deployed instrument}
\label{sec:twin}

Changes to the backend have to be verified before they are deployed, since observing time is valuable and site visits are expensive. Hardware faults are diagnosed on a laboratory setup in Cambridge, which runs a complete installation of the backend software on its own server. Additions to the software are developed and verified using the laboratory setup or a digital twin of a complete site.

\subsection{Laboratory replicas}

The Cambridge site uses a near-identical frontend receiver to those deployed to the Karoo site.  Differences in the receiver design result from supplier changes and replacements for obsolete components, but the receivers perform the same from a software perspective.  The backend contains most of the hardware of the Karoo site's processing node. The service node is not needed, since the site has mains electricity and is connected to the University~of~Cambridge's wired network.  As an identical copy of the REACH antennas is impractical indoors, the laboratory receiver's antenna port is simply terminated.  Faults originating from the receiver's electronics, such as loose RF connections and damaged DC power supplies, can be reproduced on the laboratory replica, allowing potential fixes to be tested before they are implemented at the Karoo site. For faults associated with environmental conditions including temperature stability, humidity, water ingress, or those related to the antenna's construction, the site planned at the Mullard~Radio~Astronomy~Observatory will be used.  Copies of the REACH antennas are being built, and the first have already been used to verify the cause of changes in the antenna's reflection coefficients or spectra. The Mullard site will run the same software as the Karoo site.

\subsection{Digital twin}

\begin{figure}[t]
  \centering
  \input{rsp/twin.tikz}
  \caption{The digital twin of a REACH receiver.  The twin emulates the receiver hardware so the site server and hub software can run unchanged.  Devices are emulated at their driver or serial interfaces, with the exception of the VNA.  As it relies on a proprietary application, the VNA is emulated at the level of the Python software.  Measurements are generated by a receiver model built on real observations, and tracks the receiver's state with inputs from the virtual hardware.  Faults can be injected into the virtual hardware to test error handling in scenarios that would be difficult to reproduce with real hardware.}
  \label{fig:twin}
\end{figure}
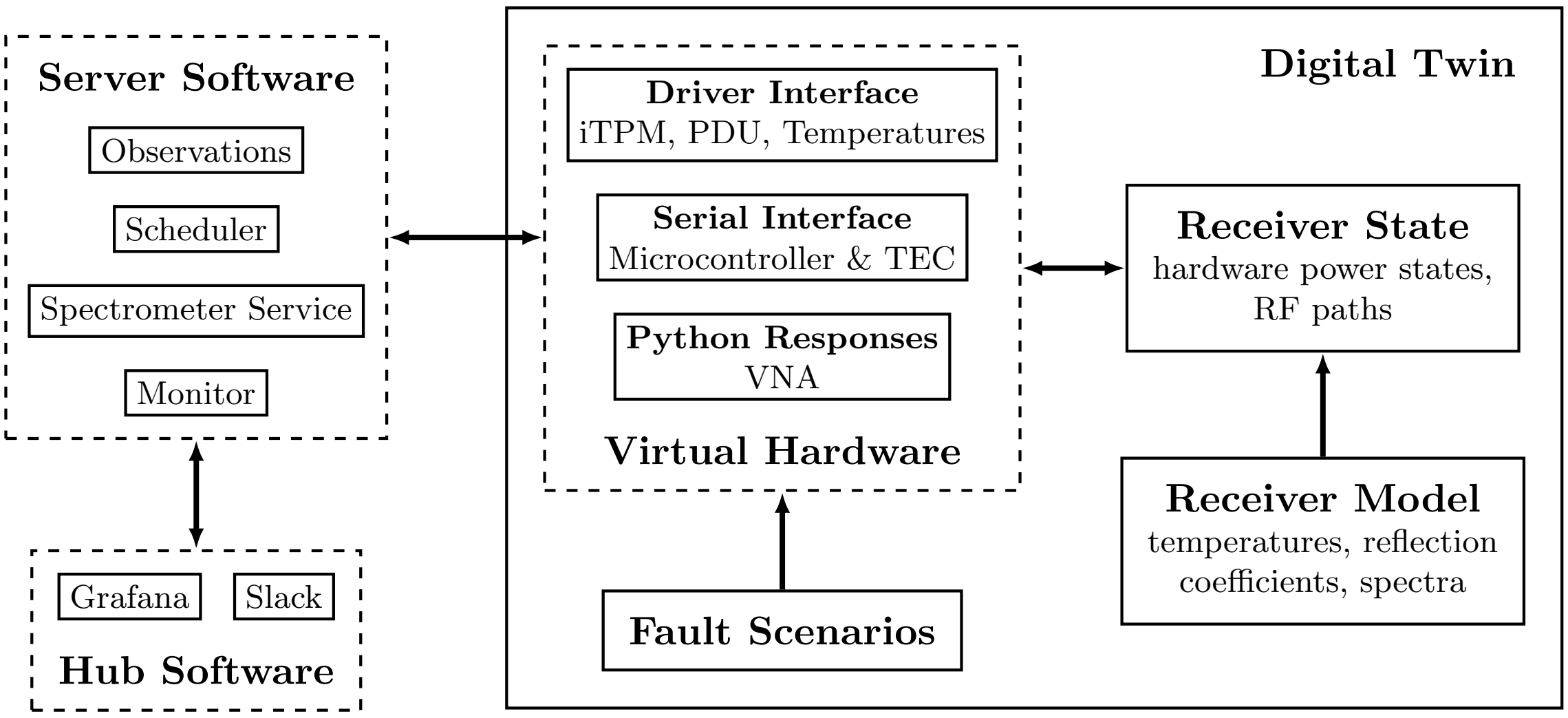

Testing multi-receiver observations, multiple sites or the interaction between services during failures would require more hardware than is available, and reproducing a specific failure on hardware is often impractical. The digital twin addresses this by simulating a site with two receivers and their shared iTPM and PDU, against which the full backend runs unmodified, including observations, the scheduler, the spectrometer and monitoring services, and the dashboards, alerts and remote control (Fig.~\ref{fig:twin}).

Devices are emulated as close to the hardware as practical so that the code paths exercised are those used on the instrument. The microcontroller and TEC controller are emulated at the level of their serial protocols on virtual serial ports, and the VNAs as servers implementing the commands issued by the backend. The iTPM, temperature probes, and PDU are emulated behind the interfaces of their drivers. The twin maintains the physical state of the site, namely the power state of each device, the position of every switch and the temperatures of the receiver, hot load, VNA and iTPM, which evolve with time constants representative of the hardware. As on the real site, devices without power cannot be detected.

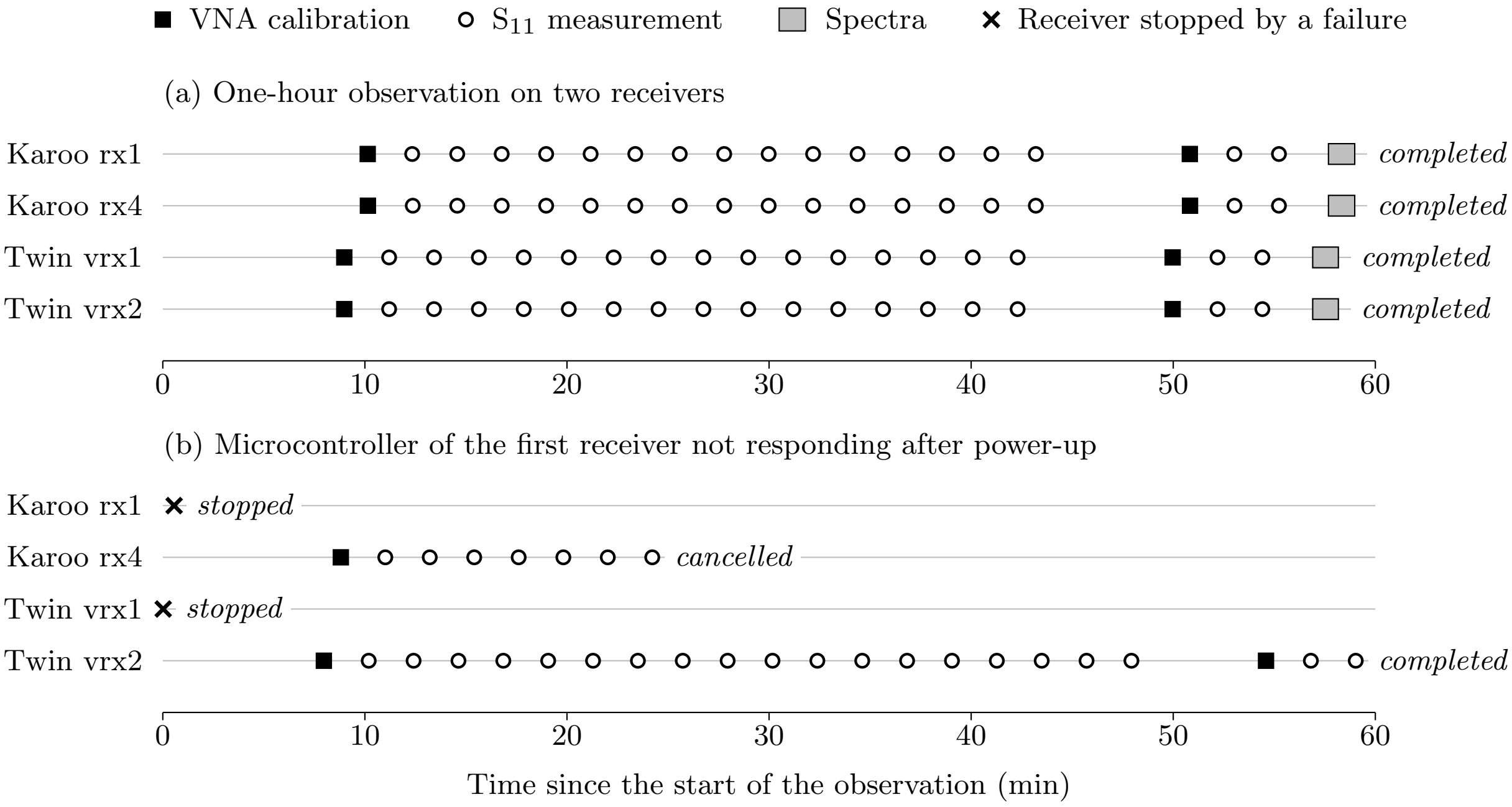
\begin{figure}[t]
  \centering
  \input{rsp/twin_timeline.tikz}
  \caption{Observations on the Karoo instrument (rx1, rx4) and the same observations run on the digital twin (vrx1, vrx2), from their output files and logs. (a)~A one-hour observation on both receivers: a VNA calibration, measurement of the reflection coefficients of the calibration sources and the antenna, a second VNA calibration at low power for the LNA, and measurements of the spectra of all sources with three-way switching, acquired together for both receivers. (b)~A failure during the commissioning of the second receiver: the microcontroller of rx1 did not respond after its frontend was switched on, so rx1 was stopped at its first operation and rx4 continued (and was later cancelled by the operator). On the twin, the failure is replayed with a scenario in which the microcontroller of vrx1 does not answer.}
  \label{fig:twintimeline}
\end{figure}

The simulated RF path follows the switch positions, and an incorrect switching sequence therefore produces incorrect data. VNA sweeps follow a one-port error model, and a VNA calibration uses whatever is connected to the port when each standard is measured, so a calibration performed with the switches in the wrong position fails its verification. Spectra and reflection coefficients are derived from a model built from a real REACH observation, which needs only to be realistic enough for the calibration and switching logic to succeed when the operations are correct, and to fail when they are not. The durations of VNA sweeps and calibrations, spectrum acquisitions and device start-ups follow those of the Karoo hardware, so that an observation recorded on the instrument runs on the twin with the same sequence of measurements and in about the same time (Fig.~\ref{fig:twintimeline}a), and a failure seen on the instrument can be replayed with a fault scenario (Fig.~\ref{fig:twintimeline}b). The twin can run faster than real time, which shortens observations by a factor of 20 in the end-to-end tests of a complete deployment.

The twin is used to test new observation configurations and operations before they are run on a receiver, to develop multi-receiver and multi-site functionality, and in the automated tests of the backend. A complete deployment of a virtual site and a hub, connected through a VPN, can also be created in virtual machines to test installation, services and remote control end-to-end. The twin can also replace part of a site. Real receivers can be operated with the twin's iTPM and PDU, for example while the iTPM is unavailable, and a real receiver can be combined with a simulated one to test multi-receiver observations on a site with a single working receiver.

\subsection{Fault injection}

Faults are defined in scenario files. A fault targets a device or a receiver and makes one of its operations fail, time out or be delayed. The operations that can be targeted range from VNA sweeps and microcontroller commands to file writes and internet requests. Faults can also disconnect a device for a given period or add an offset to a sensor reading. Each fault can be configured to begin after a number of operations or a delay and to occur a set number of times. Scenarios can be loaded while the twin is running, which allows faults to be introduced during an observation.

Several scenarios were written to reproduce failures that occurred on the deployed single-receiver instrument (Table~\ref{tab:faults}). Replaying these failures on the twin showed how the backend responded, and its behaviour was corrected where necessary. Failures of the two-receiver deployment are replayed in the same way (Fig.~\ref{fig:twintimeline}b). The scenarios are part of the automated tests, which are run before each deployment and major software updates. Most scenarios run on two receivers, a configuration that could not be tested on the single receiver deployed at the time.

\begin{wstable}[t]
  \caption{Fault scenarios of the digital twin. Scenarios marked ``Karoo'' reproduce failures of the deployed instrument; those marked ``Twin'' reproduce failures not yet observed in the field. Except for the last two, the scenarios run with two receivers, with the fault affecting one of them unless it is in the shared iTPM.}
  \begin{tabularx}{\linewidth}{@{}>{\raggedright\arraybackslash}p{4.2cm}>{\raggedright\arraybackslash}p{1.6cm}X@{}}
    \toprule
    Fault & Origin & Response of the backend \\
    \colrule
    Frontend receiver off at the start of an observation & Karoo & Receiver stopped with a diagnostic message; the other receiver continues \\
    Short microcontroller USB disconnection & Karoo & Recovered by retries; both receivers complete \\
    Long microcontroller USB disconnection & Karoo & Receiver stopped; device reported as unreadable by monitoring; the other receiver continues \\
    HDF5 write failure & Karoo & Receiver stopped; data already written are preserved; the other receiver continues \\
    iTPM programming failure & Karoo & iTPM power cycled and reprogrammed; both receivers continue \\
    Internet link down & Karoo & Observation continues; notifications discarded \\
    iTPM acquisition failure & Twin & All receivers in the observation stopped \\
    iTPM programming failing again after the power cycle & Twin & All receivers stopped; iTPM switched off \\
    VNA connection closed & Karoo & Receiver stopped; the other receiver continues \\
    Microcontroller not responding after frontend receiver power-up & Karoo & Receiver stopped at its first operation; the other receiver continues \\
    TEC controller not answering & Karoo & Receiver stopped; the other receiver continues \\
    Relay switch-off not confirmed by the portal & Karoo & Switch-off repeated every minute until the relay is off; receiver not failed \\
    Observation stopped by the scheduler or Ctrl-C & Twin & Receiver placed in standby; iTPM switched off \\
    Temperature sensor drift or failure & Twin & Visible on the dashboards \\
    \botrule
  \end{tabularx}
  \label{tab:faults}
\end{wstable}

The twin reproduces the symptoms of hardware faults, and their causes are diagnosed on the hardware. The intermittent USB disconnections of the Karoo receiver (Section~\ref{sec:operations}), for example, appear in the twin as the short and long disconnection scenarios of Table~\ref{tab:faults}, which verify the software's response to them.

\section{Deployment and operation}
\label{sec:operations}

\subsection{Single-receiver operation}

The backend nodes (i.e., the service node and processing node) were installed in August 2023, following the installation of the antenna, ground plane, and solar power infrastructure. The frontend receiver was subsequently installed in November 2023, along with the coaxial and optical fibre cables connecting the antenna site to the backend nodes. The cables were buried to protect them and to reduce their susceptibility to radio-frequency interference (RFI).

The Karoo site operated with a single antenna–receiver system from November 2023 to October 2026, spanning nearly three years of operational experience. This period provided an opportunity to identify and address critical failure points in the observation scheduling workflow, backend infrastructure, and hardware performance before transitioning to the operation of multiple antenna–receiver systems. Several challenges encountered during this period were mitigated by upgrading hardware and modifying operational procedures. The major issues encountered and the corresponding mitigation measures are summarised in Table~\ref{tab:mitigation}.

Intermittent USB disconnections on the Karoo receiver are an example of a field fault that could not be diagnosed remotely and required manual intervention at the site. During observations, the receiver's USB devices occasionally disconnected at random, and the cause was unknown. Drivers, USB power and other settings on the site server were checked remotely without result, and a site visit was planned to diagnose the problem. Several USB-over-fibre range extenders were tested as replacements for the original units, but the disconnections persisted. The cause was eventually traced to current transients in the DC power supply, induced by the sudden high current drawn by the TEC. The USB-over-fibre range extenders detected these transients as power interruptions and reset, causing USB communication errors. The power consumption of the TEC was therefore limited (Table~\ref{tab:mitigation}), although this meant that the TEC could not always maintain its target temperature during hot weather. The software components interfacing with the receiver's USB devices were also modified to tolerate intermittent disconnections, and the monitoring service was extended to record the TEC output drive alongside the availability of each device, with each disconnection recorded in the logs, so that such a correlation can be looked for remotely.

\begin{wstable}[t]
\caption{Summary of major operational issues and mitigation strategies implemented at the Karoo site.}
\renewcommand{\arraystretch}{1.2}

\begin{tabularx}{\columnwidth}{@{}
    >{\raggedright\arraybackslash}p{0.24\columnwidth}
    >{\raggedright\arraybackslash}X
    >{\raggedright\arraybackslash}X@{}
}
\toprule
Sub-system &
Issue / impact &
Mitigation (date) \\
\colrule

Frontend receiver and backend &
USB communication errors, USB-over-fibre range extender failures, fibre communication issues and server startup failures affected system reliability. &
Hardware replacements and system modifications, including increasing the output of the nominal \SI{48}{\volt} frontend receiver DC supply to \SI{51}{\volt} and reducing the TEC cooling duty cycle from 100\% to 70\% (May 2024). \\[4pt]

Frontend receiver and observation software &
VNA operation was identified as a significant source of heat generation within the frontend receiver enclosure. The TEC cooling configuration also required adjustment to suit nighttime observations. &
Modification of the observation software to adjust the waiting time following VNA activation, allowing thermal stabilisation. The TEC activation threshold was increased to \SI{5}{\degreeCelsius} above ambient temperature (May 2024). \\[4pt]

Backend server &
Disk-related errors caused the backend server to become stuck during the boot process, preventing normal system startup. &
Enabling Intel vPro remote management to facilitate remote access and recovery of the server (April 2025). \\[4pt]

Satellite communication &
Wind-induced vibrations from the shared solar-panel mounting structure caused satellite dish misalignment, affecting communication reliability. &
Relocation of the satellite dish to a dedicated supporting structure (April 2025). \\[4pt]

Data logger &
The data logger occasionally became unresponsive, interrupting data logging. &
Replacement of the existing data logger with a new unit (August 2025). \\[4pt]

Power infrastructure &
Limited battery capacity and solar generation constrained the observation duration to an average of 6--7~h per night. &
Upgrade to a higher-capacity inverter and battery, together with the addition of solar panels (October 2025). \\

\botrule
\end{tabularx}
\label{tab:mitigation}
\end{wstable}

\subsection{Two receivers on one site}

A second receiver was installed at the Karoo site in October 2026, sharing the iTPM and PDU with the first. Until then, multi-receiver operation had been tested only on the digital twin. All the observations reported in this section ran the same sequence on both receivers. A test observation with a VNA calibration and measurements of all calibration sources and antennas completed without failure, and took the same time on two receivers as on one. In the first overnight observation on both receivers, of \SI{7.9}{\hour}, the VNA calibrations passed at the first attempt, the spectra of the two receivers had identical GPS timestamps, and the duration was within \SI{0.4}{\percent} of the estimate.

Since 26 October 2026 an observation on both receivers, which switches the frontends on and off itself, has been scheduled every night. Of the 36 nights to 30 November, both receivers completed the observation on 31, rx4 alone on four, and on one night no observation ran because the scheduler had been stopped. On those four nights rx1 was stopped, twice because its frontend devices did not answer after switch-on and twice because its TEC temperature was not yet available from the monitoring service. The frontend is now power-cycled when its devices do not answer. The observations lasted a median of 0.7\% longer than the estimate of the dry run, and at most 2.5\% longer.

\subsection{Power}
The power drawn by the Karoo site (Table~\ref{tab:power}) was obtained from the load reported by its battery system, and the state of the frontends, receivers and iTPM recorded by the monitoring service. A receiver in standby adds 10--20~W to the 123~W drawn with the receivers off, the two receivers in use during VNA measurements about 210~W more, and the iTPM about 110~W more. The largest and most variable contribution is that of the TECs: the site load increases by about 1.5~W for each per cent of TEC drive, or about 100~W per receiver at the 70\% drive limit. On the 26 nights on which both receivers were observed for at least 7~h, without solar input, the site drew a median of 463~W (370--638~W), and the state of charge of the \SI{14.3}{\kilo\watt\hour} battery (Section~\ref{sec:site}) fell by a median of 29 percentage points about \SI{4.1}{\kilo\watt\hour}), from about 90\% to 61\%, and never below 44\%.

\subsection{Multi-site operation}

The hub has operated the Karoo site since October 2026 and the Cambridge laboratory site since the end of that month. Both sites run the same software and differ only in their site configuration files. The Cambridge site is used for laboratory testing: it has no battery system and is connected directly to the internet, observations are usually run by hand on a single receiver, and hardware failures are expected, so its alert rules are paused. The two sites have very different links, with round-trip times through the tunnel of about \SI{700}{\milli\second} to Karoo and \SI{13}{\milli\second} to Cambridge. Over the six weeks following the installation of the second receiver, the Karoo tunnel, including remote control and SSH sessions, carried \SIrange{12}{48}{\mega\byte} per day, about \SI{20}{\mega\byte} on average. The Cambridge tunnel carried about \SI{1}{\mega\byte} per day. These figures exclude the daily copies of the observation files, about \SI{290}{\mega\byte} per receiver, which are sent outside the tunnel.

The hub lost contact with the Karoo site three times after its commissioning, for between half an hour and eight hours, because of satellite link outages. Observations continued on the site during these outages, and the tunnel was re-established without intervention once the link recovered. The number of alerts raised for the Karoo site fell from over a hundred in the week the second receiver was installed to about ten per week by the end of November, as the faults found during commissioning were corrected.

\section{Design choices and lessons learned}
\label{sec:lessons}

Several choices in the design of the backend trade one property for another, and some were made only after problems on the deployed instrument. They apply to other remotely deployed instruments as well.

\begin{description}
    \item[Monitoring data are queried.] Keeping metrics and logs at the sites means that the satellite link carries only what is viewed or evaluated, and that observations and monitoring do not depend on the link. The cost is the behaviour during an outage: while a site is unreachable, only the alert reporting this fires, and the other alert rules keep their last state. Rules on the logs look at the last five minutes, so errors logged during a longer outage raise no alert when the link recovers. They remain in the site's logs and appear on its dashboards.
    \\
    \item[Receivers perform operations simultaneously where possible.]  Most observations run the same operations on each receiver at the same time, with each receiver controlled by its own thread and the threads kept in step at synchronisation points.  The benefit is that both receivers produce measurements at the same timestamps, and the iTPM can measure both receivers with a single acquisition.  The cost is that each synchronisation point ensures the observation follows the time taken by the slowest receiver.  The receivers share the same design and configuration, so their operations take similar times, and a receiver that fails is removed from the synchronisation.  When different observations run concurrently on different receivers, neither has to wait for the other, at the cost of complexity in the software.
\\
    \item[Shared hardware is held through leases.] A process that crashes, or is stopped by the scheduler, may not release the devices it is using. The spectrometer service therefore keeps a lease on the iTPM for each client process and releases it when the process ends, so that a crashed observation cannot leave the iTPM powered. When the last client releases the iTPM while acquisitions are pending, they are cancelled before the iTPM is switched off. Device locks and in-use marks are file locks, which the kernel releases when their process ends, so that no lock outlives its owner.
\\
    \item[Alerts depend on whether a device is in use.] Since receivers and the iTPM are switched off whenever they are not needed, most devices are unreadable most of the time. An alert on every unreadable device would fire continuously and be ignored. Marking devices in use lets the monitoring distinguish a device that is off from one that has failed, and alerts are raised only for the latter.
\\
\item[Vendor software is the hardest component to run unattended.] The VNAs are controlled through their vendor's applications, which are designed for interactive use. Each VNA's application runs in its own control group, so that an observation can restart it without affecting other receivers. Observations send commands through a network port opened by the application, which passes them to the VNA's firmware over a proprietary protocol. Before an instance of the application is closed, its network port must be released, or it remains unavailable to the next instance. Measurement timeouts must follow the instrument's settings, and are derived from an approximation of the VNA's sweep time using the requested number of frequency points, averaging factor, and intermediate frequency bandwidth. An application that stops responding is restarted unless another program or an observation is using it, and the USB service shared by the VNA applications, which keeps the devices it has opened, is restarted when a VNA has been reconnected.
\\
    \item[Devices are emulated at their interfaces.] Since the devices are emulated at their serial and network interfaces (Section~\ref{sec:twin}), the tests exercise the code that talks to the hardware, where most of the field failures in Table~\ref{tab:faults} occurred. The cost is that the emulators have to follow changes to the firmware and to the commands used. The twin's data only need to be good enough for the logic of the observations to be tested. With each field failure kept as a scenario in the automated tests, the behaviour of the backend after a fault is specified by the tests.
\\

    \item[Remote control goes through a chat service.] Commands addressed to a bot in Slack, which the collaboration already uses, need no client software, and the replies are visible to all operators. The cost is a dependence on a commercial service, which requires the proxy on the hub (Section~\ref{sec:monitoring}) and SSH access as a fallback.
\end{description}

\section{Conclusions}
\label{sec:conclusions}

We have described the backend of the REACH global \SI{21}{\centi\meter} experiment, from the receivers to the site router, together with the software that operates it. Observations are defined as sequences of operations and run on one or more receivers sharing a single spectrometer. A failure confined to one receiver stops only that receiver, while some failures of the shared iTPM stop the whole observation. Devices are powered only when required, and all sites are monitored and controlled from a central hub with little monitoring and control traffic over their satellite links. The backend is developed and verified away from the deployed instrument, on a laboratory replica and on a digital twin into which faults can be injected, and failures observed in the field are kept as fault scenarios in the automated tests.

The twin is a tool for verifying the software: it reproduces the symptoms of hardware faults but not their causes, models the RF chain only through data measured on the instrument, and the timing of the devices only through the durations of their operations. Hardware faults are diagnosed on the Cambridge setup. Two receivers have observed together on most nights at the Karoo site since 26 October 2026, with simultaneous spectra from their shared iTPM. Both sites are operated from a single hub, over links of very different latency and capacity.

A third antenna and receiver will be installed at the Karoo site in 2027, and a site at the Mullard Radio Astronomy Observatory will allow antennas to be tested in the field near Cambridge. The iTPM will be replaced by a spectrometer based on an RF system-on-chip (RFSoC), which will process more antennas on a single board over a larger bandwidth, with lower power consumption. Since the spectrometer is accessed through a single interface, shared by the spectrometer service and the twin, the new spectrometer can be developed and verified against the twin before it is deployed. Data volumes will grow with the bandwidth and the number of receivers, and quality checks and RFI flagging will be run on the site server after each observation, so that only their results and reduced data need to cross the satellite link.

\section*{Software availability}
The REACH backend software and source code are available from the corresponding author on reasonable request.

\section*{Acknowledgements}
REACH is hosted by the South African Radio Astronomy Observatory, which is a facility of the National Research Foundation, an agency of the Department of Science, Technology and Innovation.

\bibliographystyle{ws-jai}
\bibliography{references}

\end{document}

%% file: rsp/site.tikz
\begin{tikzpicture}[
    font=\small,
    >={Latex[length=2mm]},
    block/.style={draw, thick, align=center, inner sep=3pt},
    dotted_block/.style={draw, dotted, align=center, inner sep=3pt},
    ext/.style={draw, rounded corners=2mm, align=center, inner sep=2.5pt},
    coax/.style={->},
    power/.style={->, dashed},
    power_dc/.style={->, dashed, line width=1.5pt},
    fibre_one_way/.style={->, line width=1.5pt},
    fibre_two_way/.style={<->, line width=1.5pt},
    lbl/.style={fill=white, inner sep=3pt},
]

\node[block] (sn) at (0,-3)
    {\textbf{\normalsize Service Node}\\ Battery, Inverter\\ $2\times\SI{48}{\volt}$ supply, Modem, Router};
\node[block] (rx1) at (-5, 3.5)
    {\textbf{\normalsize Frontend Receiver 1}\\ Calibrators, RF switches\\ LNA, VNA, TEC, Microcontroller\\ RF \& USB Transmitters};
\node[block] (rx2) at (5,3.5)
    {\textbf{\normalsize Frontend Receiver 2}\\ Calibrators, RF switches\\ LNA, VNA, TEC, Microcontroller\\ RF \& USB Transmitters};
\node[block] (pn) at (0, 0)
    {\textbf{\normalsize Processing Node}\\ Site server, iTPM spectrometer\\ Network switch, GPS clock, PDU};

\node[ext, anchor=west] (pv) at ($(sn.east)+(2.7, -0.3)$) {Solar panels};
\node[ext, anchor=east] (dish) at ($(sn.west)+(-2.7,-0.3)$) {Satellite dish};
\node[ext, anchor=south] (ant1) at ($(rx1.north)+(0.0,0.50)$) {Dipole};
\node[ext, anchor=south] (ant2) at ($(rx2.north)+(0.0,0.50)$) {Monopole};
\node[ext, anchor=south] (gps) at ($(pn.north)+(0,0.5)$) {GPS antenna};

\draw[power_dc] (pv.west) -- (pv.west -| sn.east);
\draw[coax] (dish.east) -- (dish.east -| sn.west);
\draw[coax] (ant1.south) -- (ant1.south |- rx1.north);
\draw[coax] (ant2.south) -- (ant2.south |- rx2.north);
\draw[coax] (gps.south) -- (gps.south |- pn.north);

\draw[coax] ($(sn.west)+(0,0.3)$) -| node[lbl, pos=0.75] {\SI{48}{\volt}} ($(rx1.south)+(0, 0.04)$);
\draw[coax] ($(sn.east)+(0,0.3)$) -| node[lbl, pos=0.75] {\SI{48}{\volt}} ($(rx2.south)+(0, 0.04)$);

\coordinate (net) at ($(sn.north)+(1, 0.0)$);
\coordinate (ac)  at ($(sn.north)+(-1,-0.0)$);
\draw[fibre_two_way] (net) -- node[lbl] {Network} (net |- pn.south);
\draw[power] (ac) -- node[lbl] {\SI{230}{\volt}} (ac |- pn.south);

\draw[fibre_one_way] ($(rx1.east)+(0,0.3)$) -|  ($(pn.north)+(-1.3,0.0)$);
\draw[fibre_one_way] ($(rx2.west)+(0,0.3)$) -|  ($(pn.north)+(1.3,0.0)$);
\draw[fibre_two_way] ($(rx1.east)+(0,-0.3)$) -|  ($(pn.north)+(-1.7,0.0)$);
\draw[fibre_two_way] ($(rx2.west)+(0,-0.3)$) -|  ($(pn.north)+(1.7,0.0)$);

\usetikzlibrary{fit} 

\node[draw, dotted, thick, inner sep=6pt, fit=(gps)(dish)(pv)] (outer) {};
\node[anchor=north west, inner sep=4pt, align=left, font=\footnotesize\bfseries] at ($(outer.north west)+(0.1,-0.1)$) {Backend};

\node[draw, dotted, thick, inner sep=12pt, fit=(ant1)(rx1)] (outer) {};
\node[anchor=north west, inner sep=4pt, align=left, font=\footnotesize\bfseries] at ($(outer.north west)+(0.1,-0.1)$) {Antenna 1};

\node[draw, dotted, thick, inner sep=12pt, fit=(ant2)(rx2)] (outer) {};
\node[anchor=north west, inner sep=4pt,align=left, font=\footnotesize\bfseries] at ($(outer.north west)+(0.1,-0.1)$) {Antenna 2};

\end{tikzpicture}

%% file: rsp/multi_receiver.tikz
\begin{tikzpicture}[
    font=\small,
    >={Latex[length=2mm]},
    rowlabel/.style={fill=white, align=center, anchor=east, minimum height=1cm, inner sep=1mm},
    event/.style={draw, thick, align=center, anchor=west, minimum height=1.3cm, inner sep=2mm},
    sharedevent/.style={draw, thick, align=center, anchor=west, minimum height=1.3cm, inner sep=2mm, fill=lightgray},
    fail/.style={draw, thick, dashed, align=center, anchor=west, minimum height=1.3cm, inner sep=2mm, fill=white},
    sync/.style={dotted}
]

\def\sep{0.2}
\def\ext{0.5}

\node[rowlabel] (rx1) at (0,1.75) {Receiver 1};
\node[rowlabel] (rx2) at (0,0) {Receiver 2};
\node[rowlabel] (tpm) at (0,-1.75) {iTPM};

\node[event, text width=3cm] (cal1) at ($(rx1.east)+(\sep,0)$) {VNA calibration};
\node[event] (vna1) at ($(cal1.east)+(\sep,0)$) {VNA\\ measurement};
\node[event] (cal2) at ($(rx2.east)+(\sep,0)$) {VNA calibration};
\node[event] (vna2) at ($(cal2.east)+(\sep,0)$) {VNA\\ measurement};

\coordinate (sync1) at ($(vna1.east)+(\sep,0)$);
\draw[sync] ($(sync1 |- rx1.north)+(0,\ext)$) -- ($(sync1 |- tpm.south)+(0,-\ext)$);

\node[sharedevent] (spec1) at ($(sync1 |- tpm.east)+(\sep,0)$) {Spectrum\\ measurement};

\coordinate (sync2) at ($(spec1.east)+(\sep,0)$);
\draw[sync] ($(sync2 |- rx1.north)+(0,\ext)$) -- ($(sync2 |- tpm.south)+(0,-\ext)$);

\node[event] (vna3) at ($(sync2 |- rx1.east)+(\sep,0)$) {VNA\\ measurement};

\coordinate (sync3) at ($(vna3.east)+(\sep,0)$);
\draw[sync] ($(sync3 |- rx1.north)+(0,\ext)$) -- ($(sync3 |- tpm.south)+(0,-\ext)$);

\node[sharedevent] (spec2) at ($(sync3 |- tpm.east)+(\sep,0)$) {Spectrum\\ measurement};

\path let \p1=($(sync2)+(\sep,0)$), \p2=(spec2.east) in
    node[fail, minimum width={\x2-\x1}] (err) at ($(sync2 |- rx2.east)+(\sep,0)$) {Error, receiver on standby};

\coordinate (axis) at ($(rx1.west)!0.5!(spec2.east)$);
\draw[->] ($(axis |- tpm.south)+(-1,-1)$) -- ($(axis |- tpm.south)+(0.5,-1)$) node[anchor=west] {\textit{time}};

\end{tikzpicture}

%% file: rsp/hub.tikz
\begin{tikzpicture}[
    font=\small,
    >={Latex[length=2mm]},
    lbl/.style={fill=white, align=center, anchor=center, inner sep=1mm},
    box/.style={draw, thick, align=center, anchor=center, inner sep=3mm},
    twoway/.style={<->, thick},
    oneway/.style={->, thick}
]

\def\vert{3}

\node[box] (grafana) at (-4,0) {\textbf{\normalsize Grafana}\\ dashboards \& alerts};
\node[box] (proxy) at (4,0) {\textbf{\normalsize Slack proxy}\\ remote commands};

\node[draw, thick, dotted, rounded corners,
    inner sep=8mm,
    fit=(grafana)(proxy),
    label={[anchor=south east, inner sep=2mm, font=\bfseries]south east:Hub}
] (hub) {};

\node[box] (karoo) at (-5,-1.4*\vert) {\textbf{\normalsize Karoo Site}\\ 2 receivers};
\node[box] (cambridge) at (0,-1.4*\vert) {\textbf{\normalsize Cambridge Site}\\ 1 receiver};
\node[box] (mrao) at (5,-1.4*\vert) {\textbf{\normalsize Future Sites}\\ Mullard Observatory};

\node[box, anchor=north] (web) at (-4,1.2*\vert) {\textbf{\normalsize Website}\\ viewing dashboards};
\node[box, anchor=north] (slack) at (4,1.2*\vert) {\textbf{\normalsize Slack channels}};

\draw[oneway] (grafana.north) -- (web.south);
\draw[twoway] (proxy.north) -- (slack.south);

\coordinate (alertmid) at ($(grafana.east)!0.5!(proxy.west)$);
\draw[oneway] (grafana.east) -- (alertmid) |- node[lbl, pos=0.75] {alerts} (slack.west);

\coordinate (karoomid) at ($(karoo.north)!0.5!(karoo.north |- hub.south)$);
\coordinate (mraomid) at ($(mrao.north)!0.5!(mrao.north |- hub.south)$);

\draw[twoway] (karoo.north) -- (karoomid) -| ($(cambridge.north |- hub.south)+(-0.5,0)$);
\draw[twoway] (mrao.north) -- (mraomid) -| ($(cambridge.north |- hub.south)+(0.5,0)$);
\draw[twoway] (cambridge.north) -- node[lbl, inner sep=2mm] {\textbf{WireGuard VPN}\\ monitoring \& control} (cambridge.north |- hub.south);

\end{tikzpicture}

%% file: rsp/dashboard.tikz

\begin{tikzpicture}[
    font=\small,
    panel/.style={draw, thick},
    ptitle/.style={anchor=north west, inner sep=3pt, font=\footnotesize\bfseries},
    tile/.style={draw, align=center, anchor=north west, inner sep=1pt},
    status/.style={align=center, anchor=center, inner sep=1pt},
    rowlbl/.style={anchor=west, inner sep=1pt, font=\footnotesize\bfseries},
    section/.style={anchor=south west, inner sep=0pt, font=\normalsize\bfseries},
    grid/.style={lightgray, very thin},
    tick/.style={font=\scriptsize, inner sep=1.5pt},
    rxone/.style={thick},
    rxfour/.style={thick, gray, dashed}
]

\node[section] at (0,0.15) {Overview};
\draw[panel] (0.00,0.00) rectangle ++(5.47,-1.65);
\node[ptitle] at (0.00,0.00) {Now};
\node[status] at (2.73,-1.05) {\texttt{reachcal11\_more\_sky} on rx1, rx4\\ 4 min done, 7 h 46 min left};
\draw[panel] (5.67,0.00) rectangle ++(5.47,-1.65);
\node[ptitle] at (5.67,0.00) {Next};
\node[status] at (8.40,-1.05) {Nothing scheduled};
\draw[panel] (11.33,0.00) rectangle ++(5.47,-1.65);
\node[ptitle] at (11.33,0.00) {Last failure};
\node[status] at (14.07,-1.05) {\texttt{measure\_s11} on rx1, rx4\\ 4 d 2 h ago\\ rx1: \texttt{wait\_for\_temperature}};
\draw[panel] (0.00,-1.85) rectangle ++(8.30,-1.55);
\node[ptitle] at (0.00,-1.85) {Site};
\node[tile, minimum width=1.95cm, minimum height=1.00cm] at (0.10,-2.30) {{\footnotesize\strut Site link}\\ {\normalsize\strut Reachable}};
\node[tile, minimum width=1.95cm, minimum height=1.00cm] at (2.15,-2.30) {{\footnotesize\strut Monitoring}\\ {\normalsize\strut \SI{49}{\second}}};
\node[tile, minimum width=1.95cm, minimum height=1.00cm] at (4.20,-2.30) {{\footnotesize\strut TPM}\\ {\normalsize\strut Off}};
\node[tile, minimum width=1.95cm, minimum height=1.00cm] at (6.25,-2.30) {{\footnotesize\strut Disk free}\\ {\normalsize\strut \SI{77}{\percent}}};
\draw[panel] (8.50,-1.85) rectangle ++(8.30,-1.55);
\node[ptitle] at (8.50,-1.85) {Power};
\node[tile, minimum width=2.63cm, minimum height=1.00cm] at (8.60,-2.30) {{\footnotesize\strut Battery}\\ {\normalsize\strut \SI{93}{\percent}}};
\node[tile, minimum width=2.63cm, minimum height=1.00cm] at (11.33,-2.30) {{\footnotesize\strut Load}\\ {\normalsize\strut \SI{226}{\watt}}};
\node[tile, minimum width=2.63cm, minimum height=1.00cm] at (14.07,-2.30) {{\footnotesize\strut PV}\\ {\normalsize\strut \SI{0}{\watt}}};

\node[rowlbl] at (0,-3.82) {rx1};
\draw[panel] (0.30,-4.05) rectangle ++(7.66,-1.55);
\node[ptitle] at (0.30,-4.05) {Status};
\node[tile, minimum width=2.42cm, minimum height=1.00cm] at (0.40,-4.50) {{\footnotesize\strut Observation}\\ {\normalsize\strut Running}};
\node[tile, minimum width=2.42cm, minimum height=1.00cm] at (2.92,-4.50) {{\footnotesize\strut Front end}\\ {\normalsize\strut On}};
\node[tile, minimum width=2.42cm, minimum height=1.00cm] at (5.44,-4.50) {{\footnotesize\strut Devices}\\ {\normalsize\strut All readable}};
\draw[panel] (8.16,-4.05) rectangle ++(8.64,-1.55);
\node[ptitle] at (8.16,-4.05) {TEC};
\node[tile, minimum width=2.75cm, minimum height=1.00cm] at (8.26,-4.50) {{\footnotesize\strut TEC}\\ {\normalsize\strut \SI{25.09}{\celsius}}};
\node[tile, minimum width=2.75cm, minimum height=1.00cm] at (11.11,-4.50) {{\footnotesize\strut TEC error}\\ {\normalsize\strut Settling}};
\node[tile, minimum width=2.75cm, minimum height=1.00cm] at (13.95,-4.50) {{\footnotesize\strut TEC drive of max}\\ {\normalsize\strut \SI{0}{\percent}}};
\draw[lightgray, thick] (0.15,-4.05) -- (0.15,-5.60);

\node[rowlbl] at (0,-6.02) {rx4};
\draw[panel] (0.30,-6.25) rectangle ++(7.66,-1.55);
\node[ptitle] at (0.30,-6.25) {Status};
\node[tile, minimum width=2.42cm, minimum height=1.00cm] at (0.40,-6.70) {{\footnotesize\strut Observation}\\ {\normalsize\strut Running}};
\node[tile, minimum width=2.42cm, minimum height=1.00cm] at (2.92,-6.70) {{\footnotesize\strut Front end}\\ {\normalsize\strut On}};
\node[tile, minimum width=2.42cm, minimum height=1.00cm] at (5.44,-6.70) {{\footnotesize\strut Devices}\\ {\normalsize\strut All readable}};
\draw[panel] (8.16,-6.25) rectangle ++(8.64,-1.55);
\node[ptitle] at (8.16,-6.25) {TEC};
\node[tile, minimum width=2.75cm, minimum height=1.00cm] at (8.26,-6.70) {{\footnotesize\strut TEC}\\ {\normalsize\strut \SI{24.67}{\celsius}}};
\node[tile, minimum width=2.75cm, minimum height=1.00cm] at (11.11,-6.70) {{\footnotesize\strut TEC error}\\ {\normalsize\strut Settling}};
\node[tile, minimum width=2.75cm, minimum height=1.00cm] at (13.95,-6.70) {{\footnotesize\strut TEC drive of max}\\ {\normalsize\strut \SI{0}{\percent}}};
\draw[lightgray, thick] (0.15,-6.25) -- (0.15,-7.80);

\node[section] at (0,-8.45) {Reflection coefficients};

\draw[panel] (0.00,-8.60) rectangle ++(4.05,-3.30);
\node[ptitle] at (0.00,-8.60) {\texttt{10\_ohm\_source}};
\begin{scope}[shift={(0.1500cm,-4.4652cm)}, x=0.01800cm, y=0.95652cm]  
  \foreach \f in {50,100,150,200} {\draw[grid] (\f,-7.25) -- (\f,-4.95); \node[tick, anchor=north] at (\f,-7.25) {\f};}
  \foreach \d in {-5,-5.5,-6,-6.5,-7} {\draw[grid] (50,\d) -- (200,\d); \node[tick, anchor=east] at (50,\d) {\pgfmathprintnumber[fixed, fixed zerofill, precision=1]{\d}};}
  \draw (50,-7.25) rectangle (200,-4.95);
  \begin{scope}
    \clip (50,-7.25) rectangle (200,-4.95);
    \draw[rxone] plot[smooth, tension=0.5] coordinates {(50,-5.362) (52,-5.362) (54,-5.41) (56,-5.48) (58,-5.526) (60,-5.526) (62,-5.5) (64,-5.495) (66,-5.536) (68,-5.604) (70,-5.655) (72,-5.662) (74,-5.639) (76,-5.629) (78,-5.663) (80,-5.728) (82,-5.783) (84,-5.797) (86,-5.777) (88,-5.764) (90,-5.791) (92,-5.852) (94,-5.91) (96,-5.931) (98,-5.915) (100,-5.9) (102,-5.92) (104,-5.977) (106,-6.036) (108,-6.063) (110,-6.053) (112,-6.036) (114,-6.05) (116,-6.102) (118,-6.162) (120,-6.195) (122,-6.19) (124,-6.173) (126,-6.182) (128,-6.228) (130,-6.288) (132,-6.325) (134,-6.326) (136,-6.31) (138,-6.314) (140,-6.354) (142,-6.413) (144,-6.455) (146,-6.461) (148,-6.447) (150,-6.447) (152,-6.482) (154,-6.538) (156,-6.584) (158,-6.596) (160,-6.584) (162,-6.581) (164,-6.61) (166,-6.664) (168,-6.712) (170,-6.729) (172,-6.721) (174,-6.716) (176,-6.74) (178,-6.79) (180,-6.839) (182,-6.862) (184,-6.857) (186,-6.851) (188,-6.87) (190,-6.916) (192,-6.966) (194,-6.994) (196,-6.993) (198,-6.986) (200,-7.001)};
    \draw[rxfour] plot[smooth, tension=0.5] coordinates {(50,-5.294) (52,-5.273) (54,-5.346) (56,-5.465) (58,-5.535) (60,-5.512) (62,-5.439) (64,-5.407) (66,-5.467) (68,-5.581) (70,-5.662) (72,-5.653) (74,-5.585) (76,-5.544) (78,-5.589) (80,-5.698) (82,-5.786) (84,-5.792) (86,-5.731) (88,-5.683) (90,-5.714) (92,-5.815) (94,-5.909) (96,-5.928) (98,-5.876) (100,-5.823) (102,-5.841) (104,-5.933) (106,-6.031) (108,-6.063) (110,-6.02) (112,-5.965) (114,-5.971) (116,-6.052) (118,-6.151) (120,-6.195) (122,-6.163) (124,-6.107) (126,-6.102) (128,-6.172) (130,-6.271) (132,-6.324) (134,-6.304) (136,-6.25) (138,-6.236) (140,-6.294) (142,-6.39) (144,-6.452) (146,-6.443) (148,-6.393) (150,-6.371) (152,-6.418) (154,-6.51) (156,-6.579) (158,-6.581) (160,-6.536) (162,-6.508) (164,-6.544) (166,-6.63) (168,-6.704) (170,-6.717) (172,-6.678) (174,-6.646) (176,-6.671) (178,-6.75) (180,-6.827) (182,-6.851) (184,-6.819) (186,-6.785) (188,-6.801) (190,-6.872) (192,-6.95) (194,-6.983) (196,-6.959) (198,-6.925) (200,-6.932)};
  \end{scope}
\end{scope}

\draw[panel] (4.25,-8.60) rectangle ++(4.05,-3.30);
\node[ptitle] at (4.25,-8.60) {\texttt{36\_ohm\_source}};
\begin{scope}[shift={(4.4000cm,11.3543cm)}, x=0.01800cm, y=1.25714cm]  
  \foreach \f in {50,100,150,200} {\draw[grid] (\f,-18.1) -- (\f,-16.35); \node[tick, anchor=north] at (\f,-18.1) {\f};}
  \foreach \d in {-16.5,-17,-17.5,-18} {\draw[grid] (50,\d) -- (200,\d); \node[tick, anchor=east] at (50,\d) {\pgfmathprintnumber[fixed, fixed zerofill, precision=1]{\d}};}
  \draw (50,-18.1) rectangle (200,-16.35);
  \begin{scope}
    \clip (50,-18.1) rectangle (200,-16.35);
    \draw[rxone] plot[smooth] coordinates {(51,-16.86) (62,-17.15) (76,-17.65) (88,-17.43) (103,-17.11) (118,-17.29) (132,-17.77) (147,-17.6) (163,-17.23) (179,-17.29) (200,-17.94)};
    \draw[rxfour] plot[smooth] coordinates {(51,-16.47) (66,-16.86) (90,-16.56) (112,-16.88) (126,-17) (138,-16.95) (156,-17.07) (174,-17.15) (185,-17.33) (200,-17.67)};
  \end{scope}
\end{scope}

\draw[panel] (8.50,-8.60) rectangle ++(4.05,-3.30);
\node[ptitle] at (8.50,-8.60) {\texttt{69\_ohm\_source}};
\begin{scope}[shift={(8.6500cm,17.1154cm)}, x=0.01800cm, y=1.69231cm]  
  \foreach \f in {50,100,150,200} {\draw[grid] (\f,-16.85) -- (\f,-15.55); \node[tick, anchor=north] at (\f,-16.85) {\f};}
  \foreach \d in {-15.6,-16,-16.4,-16.8} {\draw[grid] (50,\d) -- (200,\d); \node[tick, anchor=east] at (50,\d) {\pgfmathprintnumber[fixed, fixed zerofill, precision=1]{\d}};}
  \draw (50,-16.85) rectangle (200,-15.55);
  \begin{scope}
    \clip (50,-16.85) rectangle (200,-15.55);
    \draw[rxone] plot[smooth] coordinates {(52,-16.1) (59,-15.99) (76,-15.68) (88,-15.79) (106,-16.3) (121,-16.12) (132,-15.91) (144,-16.05) (159,-16.43) (171,-16.54) (182,-16.44) (200,-16.12)};
    \draw[rxfour] plot[smooth] coordinates {(52,-16.44) (62,-16.21) (76,-16.38) (88,-16.65) (103,-16.51) (118,-16.39) (132,-16.48) (147,-16.56) (162,-16.51) (174,-16.54) (188,-16.44) (200,-16.21)};
  \end{scope}
\end{scope}

\draw[panel] (12.75,-8.60) rectangle ++(4.05,-3.30);
\node[ptitle] at (12.75,-8.60) {\texttt{50\_ohm\_cold}};
\begin{scope}[shift={(12.9000cm,-6.0692cm)}, x=0.01800cm, y=0.08462cm]  
  \foreach \f in {50,100,150,200} {\draw[grid] (\f,-63) -- (\f,-37); \node[tick, anchor=north] at (\f,-63) {\f};}
  \foreach \d in {-40,-50,-60} {\draw[grid] (50,\d) -- (200,\d); \node[tick, anchor=east] at (50,\d) {\pgfmathprintnumber[fixed, fixed zerofill, precision=0]{\d}};}
  \draw (50,-63) rectangle (200,-37);
  \begin{scope}
    \clip (50,-63) rectangle (200,-37);
    \draw[rxone] plot[smooth] coordinates {(51,-46.1) (72,-43.5) (102,-41) (131,-39.6) (155,-39) (179,-39.3) (200,-40.4)};
    \draw[rxfour] plot[smooth] coordinates {(51,-47.4) (72,-47.8) (90,-47.2) (114,-47.8) (137,-50.4) (155,-54.7) (173,-59.9) (182,-61.3) (191,-58.4) (200,-53.2)};
  \end{scope}
\end{scope}

\node[anchor=north] at (8.40,-12.00) {Frequency (MHz)};
\node[rotate=90, anchor=south] at (-0.05,-10.30) {Magnitude (dB)};
\draw[rxone] (0,-12.22) -- ++(0.6,0) node[anchor=west, inner sep=1mm] {rx1};
\draw[rxfour] (1.6,-12.22) -- ++(0.6,0) node[anchor=west, inner sep=1mm, black] {rx4};

\end{tikzpicture}

%% file: rsp/twin.tikz
\begin{tikzpicture}[
    font=\small,
    >={Latex[length=2mm]},
    block/.style={draw, thick, align=center, anchor=south, inner sep=3pt},
    wrapper/.style={draw, dashed, thick, inner sep=6pt},
    lbl/.style={inner sep=1pt, font=\normalsize\bfseries},
    arrow/.style={<->, line width=1.5pt}
]

\def\blksp{0.3}
\def\lblsp{0.3}

\node[block] (grafana) at (0,0) {Grafana};
\node[block, anchor=south west] (slack) at ($(grafana.south east)+(\blksp,0)$) {Slack};
\node[lbl, anchor=north] (hublb) at ($(grafana.south west)!0.5!(slack.south east)+(0,-\lblsp)$) {Hub Software};

\node[
    wrapper,
    fit=(grafana)(slack)(hublb)
] (hub) {};

\node[block] (mon) at ($(grafana.north west)!0.5!(slack.north east)+(0,1.5)$) {Monitor};
\node[block] (spec) at ($(mon.north)+(0,\blksp)$) {Spectrometer Service};
\node[block] (sched) at ($(spec.north)+(0,\blksp)$) {Scheduler};
\node[block] (obs) at ($(sched.north)+(0,\blksp)$) {Observations};
\node[lbl, anchor=south] (serverlb) at ($(obs.north)+(0,\lblsp)$) {Server Software};

\node[
    wrapper,
    fit=(mon)(spec)(sched)(obs)(serverlb)
] (software) {};

\node[block, anchor=west] (serial) at ($(software.east)+(2,0)$) {\textbf{Serial Interface}\\Microcontroller \& TEC};
\node[block, anchor=north] (python) at ($(serial.south)+(0,-\blksp)$) {\textbf{Python Responses}\\ VNA};
\node[block] (driver) at ($(serial.north)+(0,\blksp)$) {\textbf{Driver Interface}\\ iTPM, PDU, Temperatures};
\node[lbl, anchor=north] (hwlb) at ($(python.south)+(0,-\lblsp)$) {Virtual Hardware};

\node[
    wrapper,
    fit=(serial)(python)(driver)(hwlb)
] (hardware) {};

\coordinate (faultcoord) at (hub.east -| hardware.south);
\node[block, anchor=center, font=\normalsize\bfseries, inner sep=7pt] (faults) at (faultcoord) {Fault Scenarios};

\node[block, anchor=west, inner sep=7pt] (state) at ($(hardware.east)+(1,0)$) {\textbf{\normalsize Receiver State}\\ hardware power states,\\ RF paths};
\node[block, anchor=north, inner sep=7pt] (model) at ($(state.south)+(0,-1)$) {\textbf{\normalsize Receiver Model}\\ temperatures, reflection\\ coefficients, spectra};
\node[lbl, anchor=north east] (twinlb) at (state.east |- hardware.north) {Digital Twin};

\node[
    wrapper,
    solid,
    fit=(hardware)(faults)(state)(model)(twinlb),
    inner sep=10pt
] (twin) {};

\draw[arrow] (software.south) -- (hub.north);
\draw[arrow] (software.east) -- (software.east -| hardware.west);
\draw[arrow] (hardware.east) -- (state.west);
\draw[arrow, ->] (model.north) -- (state.south);
\draw[arrow, ->] (faults.north) -- (hardware.south);

\end{tikzpicture}

%% file: rsp/twin_timeline.tikz

\begin{tikzpicture}[
    font=\small,
    x=0.215cm, y=0.55cm,
    rowlabel/.style={anchor=east, inner sep=1mm, text height=1.6ex, text depth=0.4ex},
    leg/.style={anchor=west, inner sep=1mm, text height=1.6ex, text depth=0.4ex},
    endlabel/.style={anchor=west, inner sep=1mm, fill=white, text height=1.4ex, text depth=0.3ex, font=\footnotesize\itshape},
    title/.style={anchor=south west, inner sep=0pt},
    row/.style={lightgray, thin},
    cal/.style={draw, fill=black, minimum size=1.6mm, inner sep=0pt},
    sparam/.style={draw, thick, fill=white, circle, minimum size=1.4mm, inner sep=0pt},
    spectra/.style={draw, fill=lightgray},
    failed/.style={very thick}
]

\node[cal] at (0,1.6) {}; \node[leg] at (0.8,1.6) {VNA calibration};
\node[sparam] at (15,1.6) {}; \node[leg] at (15.8,1.6) {S$_{11}$ measurement};
\draw[spectra] (30.5,1.38) rectangle (31.8,1.82); \node[leg] at (32.3,1.6) {Spectra};
\draw[failed] (41,1.6) ++(-0.8mm,-0.8mm) -- ++(1.6mm,1.6mm) ++(-1.6mm,0) -- ++(1.6mm,-1.6mm); \node[leg] at (41.8,1.6) {Receiver stopped by a failure};

\node[title] at (0,-0.15) {(a) One-hour observation on two receivers};
\node[rowlabel] at (-0.5,-1.0) {Karoo rx1};
\draw[row] (0,-1.0) -- (60,-1.0);
\draw[spectra] (57.68,-1.20) rectangle (58.98,-0.80);
\foreach \t in {12.34,14.57,16.77,18.97,21.17,23.38,25.58,27.78,29.98,32.18,34.38,36.60,38.80,41.00,43.20,53.02,55.23} \node[sparam] at (\t,-1.0) {};
\foreach \t in {10.14,50.82} \node[cal] at (\t,-1.0) {};
\node[endlabel] at (59.58,-1.0) {completed};
\node[rowlabel] at (-0.5,-2.0) {Karoo rx4};
\draw[row] (0,-2.0) -- (60,-2.0);
\draw[spectra] (57.68,-2.20) rectangle (58.98,-1.80);
\foreach \t in {12.37,14.57,16.77,18.97,21.17,23.38,25.58,27.78,29.98,32.18,34.38,36.60,38.80,41.00,43.20,53.03,55.23} \node[sparam] at (\t,-2.0) {};
\foreach \t in {10.15,50.83} \node[cal] at (\t,-2.0) {};
\node[endlabel] at (59.58,-2.0) {completed};
\node[rowlabel] at (-0.5,-3.0) {Twin vrx1};
\draw[row] (0,-3.0) -- (60,-3.0);
\draw[spectra] (56.90,-3.20) rectangle (58.17,-2.80);
\foreach \t in {11.20,13.42,15.64,17.86,20.09,22.31,24.53,26.75,28.97,31.19,33.42,35.64,37.86,40.08,42.30,52.19,54.41} \node[sparam] at (\t,-3.0) {};
\foreach \t in {8.98,49.97} \node[cal] at (\t,-3.0) {};
\node[endlabel] at (58.77,-3.0) {completed};
\node[rowlabel] at (-0.5,-4.0) {Twin vrx2};
\draw[row] (0,-4.0) -- (60,-4.0);
\draw[spectra] (56.90,-4.20) rectangle (58.17,-3.80);
\foreach \t in {11.20,13.42,15.64,17.86,20.09,22.31,24.53,26.75,28.97,31.20,33.42,35.64,37.86,40.07,42.30,52.19,54.41} \node[sparam] at (\t,-4.0) {};
\foreach \t in {8.98,49.97} \node[cal] at (\t,-4.0) {};
\node[endlabel] at (58.77,-4.0) {completed};
\draw (0,-5.0) -- (60,-5.0);
\foreach \t in {0,10,...,60} \draw (\t,-5.0) -- (\t,-5.15) node[below, inner sep=1.5pt] {\t};
\node[title] at (0,-6.95) {(b) Microcontroller of the first receiver not responding after power-up};
\node[rowlabel] at (-0.5,-7.8) {Karoo rx1};
\draw[row] (0,-7.8) -- (60,-7.8);
\draw[failed] (0.56,-7.8) ++(-0.8mm,-0.8mm) -- ++(1.6mm,1.6mm) ++(-1.6mm,0) -- ++(1.6mm,-1.6mm);
\node[endlabel] at (1.16,-7.8) {stopped};
\node[rowlabel] at (-0.5,-8.8) {Karoo rx4};
\draw[row] (0,-8.8) -- (60,-8.8);
\foreach \t in {11.01,13.21,15.41,17.61,19.82,22.02,24.22} \node[sparam] at (\t,-8.8) {};
\foreach \t in {8.81} \node[cal] at (\t,-8.8) {};
\node[endlabel] at (24.82,-8.8) {cancelled};
\node[rowlabel] at (-0.5,-9.8) {Twin vrx1};
\draw[row] (0,-9.8) -- (60,-9.8);
\draw[failed] (0.02,-9.8) ++(-0.8mm,-0.8mm) -- ++(1.6mm,1.6mm) ++(-1.6mm,0) -- ++(1.6mm,-1.6mm);
\node[endlabel] at (0.62,-9.8) {stopped};
\node[rowlabel] at (-0.5,-10.8) {Twin vrx2};
\draw[row] (0,-10.8) -- (60,-10.8);
\foreach \t in {10.19,12.41,14.63,16.85,19.07,21.29,23.51,25.73,27.95,30.17,32.39,34.61,36.83,39.05,41.27,43.49,45.71,47.93,56.81,59.03} \node[sparam] at (\t,-10.8) {};
\foreach \t in {7.97,54.59} \node[cal] at (\t,-10.8) {};
\node[endlabel] at (59.63,-10.8) {completed};
\draw (0,-11.8) -- (60,-11.8);
\foreach \t in {0,10,...,60} \draw (\t,-11.8) -- (\t,-11.95) node[below, inner sep=1.5pt] {\t};
\node[anchor=north] at (30,-12.70) {Time since the start of the observation (min)};
\end{tikzpicture}